\documentclass[nofootinbib,preprint,superscriptaddress]{revtex4-2}

\usepackage{amsmath,graphicx,hyperref}

\allowdisplaybreaks

\newcommand{\fms}[1]{{#1}\!\!\!/}

\newcommand{\mc}{\mathcal}
\newcommand{\mr}{\mathrm}

\newcommand{\mO}{\mathcal{O}}
\newcommand{\mJ}{\mathcal{J}}
\newcommand{\mM}{\mathcal{M}}

\newcommand{\be}{\begin{equation}} 
\newcommand{\ee}{\end{equation}} 
\newcommand{\bea}{\begin{eqnarray}} 
\newcommand{\eea}{\end{eqnarray}}

\newcommand{\n}{\overline{n}}
\newcommand{\nn}{\frac{\fms{\overline{n}}}{2}}

\newcommand{\bl}[1]{{\bf{#1}}}

\newcommand{\blpu}[1]{{\bf{#1}}^{\perp}}

\newcommand{\bsp}[1]{{\boldsymbol{#1}}_{\perp}}

\newcommand{\nnb}{\nonumber} 

\newcommand{\as}{\alpha_s} 

\newcommand{\eps}{\epsilon}

\newcommand{\IR}{\eps_{\mr{IR}}}

\newcommand{\JD}{\mr{JD}}
\newcommand{\hm}{\mr{hemi}}

\newcommand{\kp}{\mathbf{k}_{\perp}^2}
\newcommand{\EJR}{E_J^2R^2}
\newcommand{\lp}{\lambda_+}
\newcommand{\lm}{\lambda_-}

\begin{document}



\title{Fragmentation to a jet using the JADE algorithm}

\def\Seoultech{Institute of Convergence Fundamental Studies and School of Natural Sciences, Seoul National University of Science and Technology, Seoul 01811, Korea}

\author{Chul Kim}
\email[E-mail:]{chul@seoultech.ac.kr}
\affiliation{\Seoultech\vspace{0.7cm}}

\begin{abstract} \vspace{0.1cm}\baselineskip 3.5ex
We study the fragmentation of an energetic parton to a jet clustered with the JADE algorithm, which is characterized by a small maximal invariant mass $M_{\rm JD}$, using soft-collinear effective theory. The fragmentation functions to the JADE jet are computed at next-to-leading order in $\as$, and they satisfy the Dokshitzer-Gribov-Lipatov-Altarelli-Parisi evolution and the momentum sum rule. When the jet energy fraction $z$ is large, the fragmentation function is refactorized into the integrated jet function and the soft function, which we apply to JADE jet production in $e^+e^-$ annihilation near threshold. Since the JADE algorithm alone merges soft particles separated by a large angle, we define the JADE jet inside a $\rm{k_T}$-type jet or a hemisphere jet by reclustering its constituents in the angular order with the invariant mass criterion. The resulting JADE jet fragmentation function is infrared finite and scale invariant, and near $z=1$ it is factorized into the hard-collinear, collinear, and collinear-soft functions. For the hemisphere jet with the center-of-mass energy $Q$, we further refactorize the soft function into the hard-soft, ultrasoft, and end-soft functions in the region $M_{\rm JD}^2/Q^2\ll 1-z\ll 1$, and resum the large logarithms to next-to-leading logarithmic accuracy. In contrast to the naive JADE jet cross section, which keeps increasing toward $z=1$, the resummed distribution vanishes at the perturbative endpoint $z=1-M_{\rm JD}^2/Q^2$, because the hemisphere jet boundary strongly restricts the phase space of the soft radiation.
\end{abstract}

\maketitle 
\newpage

\baselineskip 3.5ex 

\section{Introduction}
\label{sec:intro}

The study of a parton fragmenting into a jet is important for understanding QCD dynamics and the characteristics of jets. By analyzing the fragmentation to the observed jet, we can study jet production systematically through factorization theorems. A typical example is inclusive jet production, which can be factorized as a convolution of the partonic cross section and the fragmentation function to a jet (FFJ)~\cite{Dasgupta:2014yra,Kaufmann:2015hma,Kang:2016mcy,Dai:2016hzf}. In particular, when the jet radius $R$ is small, the factorization theorem for the inclusive jet production enables us to systematically resum large logarithms of $R$.      

The factorization formalism with the FFJ is also useful for studying jet substructure observables such as the jet mass~\cite{Idilbi:2016hoa}, the hadron or subjet energy fraction~\cite{Procura:2011aq,Baumgart:2014upa,Kaufmann:2015hma,Dai:2016hzf,Chien:2015ctp,Kaufmann:2019ksh}, the jet energy loss~\cite{Cal:2020flh,Neill:2021std,Dai:2021mxb,Caletti:2023spr}, and so on. When we consider a jet cross section that depends on some jet substructure observable $\mO$, we can schematically write the following factorization theorem~\cite{Dai:2016hzf}: 
\be
\label{facsub} 
\frac{d\sigma}{dp_T^Jd\mO} \approx \sum_{k,l} \int^1_{x_J} \frac{dx}{x} \frac{d\sigma_k (x_J/x,\mu)}{dp_T}  D_{J_l/k} (x,p_T R,\mu) \cdot \Phi_{J_l} (\mO,p_T^J R), 
\ee
where $p_T~(p_T^J)$ is the large parton (jet) transverse momentum with respect to the initial beam direction\footnote{The same factorization theorem holds for the jet energy $E_J$ instead of $p_T^J$.}, $x_J$ is the ratio of $p_T^J$ to the maximal $p_T$, $D_{J_l/k}$ is the FFJ from the parton $k$ to the jet $J_l$ initiated by the parton $l$, 
and $\Phi_{J_l}(\mO,p_T^J R)$ is the jet substructure function normalized as 
\be 
1 = \int d\mO \Phi_{J_l} (\mO,p_T^J R).
\ee 
Although the factorization theorem Eq.~\eqref{facsub} is invalid beyond the next-to-leading order (NLO) in $\as$, the formalism is still useful for resumming most large logarithms except nonglobal logarithms~\cite{Dasgupta:2001sh} to the accuracy of the next-to-leading logarithm (NLL), which resums the power series of large logarithms $(\as L)^k$ as well as $(\as L^2)^k$.  

In Eq.~\eqref{facsub}, the jet cross section, 
\be
\label{jxs} 
\Bigl(\frac{d\sigma}{dp_T^J}\Bigr)_l = \sum_k \int^1_{x_J} \frac{dx}{x} \frac{d\sigma_k (x_J/x,\mu)}{dp_T}  D_{J_l/k} (x,p_T R,\mu),  
\ee
is scale invariant, and so is the substructure function $\Phi_{J_l}$. This scale invariance is not limited to jets clustered with the commonly used $\rm{k_T}$-type algorithms~\cite{Catani:1993hr,Ellis:1993tq,Dokshitzer:1997in,Cacciari:2008gp}, but holds for any type of jet whose renormalization follows the Dokshitzer-Gribov-Lipatov-Altarelli-Parisi (DGLAP) evolution.\footnote{The same holds for a hadron described by the standard fragmentation function.}  

The jet cross section, Eq.~\eqref{jxs}, is also infrared (IR) finite, since a finite jet radius $R$ regulates the collinear divergence in the fragmenting process. 
Interestingly, IR finiteness does not require the jet to be defined by a radius $R$. More generally, if the phase space of a jet covers the whole IR-divergent region, the jet cross section is IR finite. 

The jet clustered with the JADE algorithm~\cite{JADE:1988xlj}, which we focus on in this paper, has both features, i.e., the scale invariance and the IR finiteness of the jet cross section. The JADE jet is characterized by a small maximal invariant mass~$M_{\rm JD}$, which is the criterion for merging two branches into the jet. 
The jet definition is thus intuitive, and it may provide an efficient way to search for a heavy particle decaying into strongly interacting particles. 

However, soft partons can be clustered into one jet with the small invariant mass~$M_{\rm JD}$ even when they are separated by a large angle. Such clustering is not suitable for experimental measurements. To overcome this problem, the JADE algorithm was superseded by the $\rm{k_T}$-type algorithms, which are characterized by the jet radius $R$. 

To revive the usefulness of the JADE jet, an interesting idea is to combine the two algorithms, so that the jet is characterized simultaneously by the radius $R$ and the small maximal invariant mass $M_{\rm JD}$. We first cluster a jet with a $\rm{k_T}$-type algorithm, and then recluster its constituents using the invariant mass criterion of the JADE algorithm. The cross section for the resulting jet, in hadron collisions for example, is given by the following factorization theorem: 
\be
\label{facsubJADE} 
\frac{d\sigma}{dp_T^Jdz} \approx \sum_{k,l} \int^1_{x_J} \frac{dx}{x} \frac{d\sigma_k (x_J/x,\mu)}{dp_T}  D^{\rm k_T}_{J_l/k} (x,p_T R,\mu) \cdot \Phi^{\rm JD}_{J_l} (z,p_T^J R,M_{\rm JD}),  
\ee
where $D_{J_l/k}^{\rm k_T}$ is the FFJ clustered with a $\rm{k_T}$-type algorithm, $\Phi^{\rm JD}_{J_l}$ is the JADE jet fragmentation function (JFF) inside the original $\rm{k_T}$-type jet, and $z$ is the corresponding energy (or $p_T$) fraction of the JADE jet. If we consider an additional substructure observable $\mO$ in Eq.~\eqref{facsubJADE}, it can also be systematically included in $\Phi^{\rm JD}_{J_l}$. A similar strategy, reclustering the constituents of a given jet with the JADE algorithm, has been employed together with soft drop grooming in order to define an infrared and collinear safe jet flavor through next-to-next-to-leading order~\cite{Caletti:2022hnc}.  

In the procedure leading to Eq.~\eqref{facsubJADE}, the sequence of the reclustering needs to be specified with care. In the original JADE algorithm, we search for the pair of particles $(i,j)$ with the smallest 
\be
\label{yij}
y_{ij} = 2E_iE_j(1-\cos\theta_{ij}),  
\ee
and the pair is merged if $y_{ij} < M_{\rm JD}^2$. Since $y_{ij}$ is proportional to the product of the two energies, soft gluons are likely to be combined with each other, or with a more energetic collinear gluon, before they are compared with the hard core of the jet. It is well known that, due to this feature, the leading double logarithms of the jet rates with the JADE algorithm do not exponentiate~\cite{Brown:1990nm,Catani:1991hj,Banfi:2004yd}, and the constraints on the soft and collinear phase spaces are not separated beyond one loop~\cite{Walsh:2011fz}. (In Ref.~\cite{Caletti:2022hnc} this feature is exploited to remove soft quark pairs from the jet using the soft drop~\cite{Larkoski:2014wba}.) 
If we confine the radiations inside the $\rm{k_T}$-type jet (or the hemisphere jet), the clustering of soft gluons emitted in opposite directions, which is the main source of the problem in the jet rates, is removed. 

However, even if the radiations are confined inside the $\rm{k_T}$-type jet (or the hemisphere jet), a similar problem remains in the distribution of the  JADE jet energy fraction $z$. Consider two gluons inside the jet: a soft gluon at a wide angle that is not merged into the JADE jet, and a more energetic gluon closer to the jet axis that would be merged if it were tested against the hard core alone. Since $y_{ij}$ between the two gluons can be smaller than that between the latter and the hard core, the two gluons are combined first and then merged or resolved as a whole. Hence $z$ differs from the value obtained when each emission is tested independently, and the real emission of the more energetic gluon is no longer cancelled by the virtual contribution. This miscancellation occurs over a double logarithmic region of the phase space, so that the leading logarithms of the $z$ distribution for $z<1$ at order $\as^2$ are not expected to follow from the exponentiation of the one loop result. 

This problem can be avoided if the variable for ordering the recombination is separated from the variable for testing it, as proposed in the Cambridge algorithm~\cite{Dokshitzer:1997in}. Therefore, throughout this paper, we define the JADE jet inside the $\rm{k_T}$-type jet (or the hemisphere jet) through the following procedure: 
\begin{enumerate}
\item Among the constituents of the jet, find the pair $(i,j)$ with the smallest relative angle $\theta_{ij}$, i.e., in the order of the Cambridge/Aachen~(C/A) algorithm~\cite{Dokshitzer:1997in,Wobisch:1998wt}. 
\item If $y_{ij} < M_{\rm JD}^2$ with $y_{ij}$ in Eq.~\eqref{yij}, merge the pair into a single object. Otherwise, remove the softer one from the list as a resolved subjet. 
\item Repeat the procedure until a single object is left. We call it the JADE jet, and $z$ is its energy fraction over the original jet. 
\end{enumerate}
With the angular ordering, the radiations are compared with the collinear core of the jet in the order of the angle from it, and each of them is merged into the core if it passes the JADE criterion. Hence, to leading logarithmic accuracy, the phase space constraint for multiple emissions is given by the product of the constraints for the individual emissions, which is the basis of the factorization considered in this paper. Since the ordering is irrelevant for two partons, the results at NLO are identical to those with the original JADE algorithm, and so are all the one loop results presented in this paper. 

The remaining clustering effects arise only when two radiations are closer to each other in angle than to the core, so that they are merged with each other first and tested against the core as a whole. For a jet with a fixed angular boundary, such configurations give rise to the clustering logarithms at order $\as^2$~\cite{Banfi:2005gj,Kelley:2012kj}, since a soft radiation outside the jet can be dragged into the jet by a more energetic one near the boundary. This is not the case for the JADE criterion. When two soft radiations 1 and 2 are merged with each other first, $y_{ij}$ between the merged pair and the hard core $c$ is given by $y_{(12)c}\simeq y_{1c}+y_{2c}$. If all of them are finally merged into a single JADE jet, i.e., $y_{(12)c}<M_{\rm JD}^2$, each radiation also satisfies $y_{ic}<M_{\rm JD}^2$, and the result is the same as when each radiation is merged into the hard core independently. If the merged pair of the soft radiations is resolved from the hard core, it is possible that one soft radiation, which would be merged into the hard core by the independent test, is taken out of the JADE jet. But it only shifts $z$ by its small energy. In either case the large logarithms do not arise at the accuracy considered in this paper. On the other hand, the nonglobal logarithms~\cite{Dasgupta:2001sh} from the boundary of the $\rm{k_T}$-type jet (or the hemisphere jet) start at order $\as^2$ as $\as^2 L^2$, which are not included in this paper. In the following, reclustering with the JADE algorithm always means the above procedure. 

In this paper, we study the fragmenting process to the jet clustered with the JADE algorithm using soft-collinear effective theory~(SCET)~\cite{Bauer:2000ew,Bauer:2000yr,Bauer:2001yt,Bauer:2002nz}. The paper is organized as follows. In Sec.~\ref{sec:FFJ}, we compute the FFJ for the JADE jet at NLO and show that it satisfies the DGLAP evolution and the momentum sum rule. In Sec.~\ref{sec:largez}, we consider the large $z$ region, where the FFJ is refactorized into the integrated jet function and the soft function, and apply the result to the naive JADE jet production in $e^+e^-$ annihilation near threshold. In Sec.~\ref{sec:JFF}, after reviewing the JFF for a hadron inside the $\rm{k_T}$-type jet, we compute the JADE JFF inside the $\rm{k_T}$-type jet at NLO and factorize it into the hard-collinear, collinear, and collinear-soft functions in the region $1-z\sim M_{\rm JD}^2/(\EJR)\ll 1$. In Sec.~\ref{sec:hemi}, we consider the JADE jet cross section inside the hemisphere jet in $e^+e^-$ annihilation, which we call the hemisphere JADE jet cross section. There we refactorize the soft function in the region $M_{\rm JD}^2/Q^2 \ll 1-z \ll 1$, resum the large logarithms to NLL accuracy, and present the numerical results in comparison with the naive JADE jet cross section. We conclude in Sec.~\ref{sec:conc}. 
 
\section{One-loop result of the fragmentation function to the JADE jet}
\label{sec:FFJ}  
 
We consider the fragmentation of an energetic parton to a jet with small invariant mass over a wide range of the energy fraction $z~(0<z<1)$. In this case, the fragmenting process can be described purely by collinear interactions between partons. Hence, in SCET the FFJ for the fragmentation (from a quark) can be defined in terms of collinear fields as 
\begin{align}
D^{\rm JD}_{J_k/q}(z,M_{\rm JD},\mu) &= \sum_{X}\frac{1}{2N_cz}  \int d^{D-2}\blpu{p}_J  \mr{Tr} \langle 0 | \delta \Bigl(\frac{p_J^+}{z}-\mc{P}_+\Bigr)\delta^{(D-2)}(\bsp{\mc{P}})\nn \Psi_n  \nnb\\ 
\label{defFFJ} 
&~~~~~~~~~~~\times| J_k(p_J,M_{\rm JD}) X_{\notin J}\rangle
\langle J_k(p_J, M_{\rm JD}) X_{\notin J} | \bar{\Psi}_n |0\rangle,
\end{align} 
where $M_{\rm JD}$ is the small maximal invariant mass for clustering the JADE jet, $X_{\notin J}$ denotes the final states not included in the jet, and $\Psi_n \equiv W_n^{\dagger} \xi_n$ is the gauge-invariant collinear quark field. 
Here the FFJ has been described by $n$-collinear fields. The $n$-collinear momentum for the FFJ is decomposed 
and scales as 
\be 
p^{\mu} = \n\cdot p \frac{n^{\mu}}{2} + p_{\perp}^{\mu} + n\cdot p \frac{\n^{\mu}}{2} \equiv (p_+,p_{\perp},p_-) \sim Q(1,\lambda,\lambda^2),~~~\lambda \sim \frac{M_{\rm JD}}{Q}\ll 1, 
\ee
where $Q \sim p_+ (= \n\cdot p) \sim 2E$ is a typical hard scale and comparable to the energy of the collinear particle.  
Here $n^{\mu}=(1,\bl{\hat{n}})$ and $\n^{\mu}=(1,-\bl{\hat{n}})$ are lightcone vectors satisfying $n\cdot \n = 2$. 

The one-loop result of the FFJ in Eq.~\eqref{defFFJ} is closely related to the standard jet function~\cite{Bauer:2001yt,Korchemsky:1994jb,Akhoury:1995fp,Bosch:2004th}, which describes the invariant mass distribution of collinear radiation. The NLO results for the standard jet functions $J_k^{\rm st}$ initiated by parton $k$ are given by 
\begin{eqnarray}
J^{\rm st}_q (q^2,\mu) &=& \delta (q^2) +\frac{\as C_F}{2\pi} \Bigl\{\delta (q^2) \Bigl[  \frac{3}{2} \ln  \frac{\mu^2}{M^2} 
+ \ln^2  \frac{\mu^2}{M^2}+\frac{7}{2} -\frac{\pi^2}{2}\Bigr]  \nonumber \\
\label{stjetnloq}
&&~~~ -\Bigl[ \frac{1}{q^2}\Bigl(   2 \ln  \frac{\mu^2}{q^2} +\frac{3}{2} \Bigr) \Bigr]_{M^2} \Bigr\}\ ,  \\
\label{stjetnlog}
J^{\rm st}_g (q^2,\mu) &=& \delta (q^2) + \frac{\alpha_s}{2\pi}  \Bigl\{\delta (q^2) \Bigl[C_A \Bigl( \ln^2 \frac{\mu^2}{M^2} +\frac{67}{18} -\frac{\pi^2}{2}
\Bigr) -\frac{5}{9} n_f +\frac{\beta_0}{2} \ln \frac{\mu^2}{M^2}\Bigr] \nonumber \\
&&~~~ - \Bigl[ \frac{1}{q^2} \Bigl(\frac{\beta_0}{2} + 2C_A \ln \frac{\mu^2}{q^2}\Bigr) \Bigr]_{M^2} \Bigr\}\ ,
\end{eqnarray}
where $q^2$ is the invariant mass squared of the final state and $M$ is an arbitrary reference mass. The color factors are $C_F = (N_c^2-1)/(2N_c)$, $C_A = N_c$, and $T_R = 1/2$; $n_f$ is the number of quark flavors, and $\beta_0 = 11N_c/3 - 2n_f/3$ is the leading coefficient of the beta function. 
Here $[\cdots ]_{M^2}$ is the so-called `$M^2$-distribution'. It is the dimensionful plus distribution with the upper limit $q^2 = M^2$ and is defined as 
\be 
\Bigl[f(q^2)\Bigr]_{M^2} = f(q^2) - \delta(q^2) \int^{M^2}_0 dp^2 f(p^2). 
\ee

In the one-loop corrections to the jet functions in Eqs.~\eqref{stjetnloq} and \eqref{stjetnlog}, the parts proportional to 
$\delta(q^2)$ can be interpreted as the virtual contributions plus the real contributions in the range $0 < q^2 < M^2$. Hence they become `in-jet' contributions to the FFJs for the JADE jet that are proportional to $\delta(1-z)$. We call these in-jet contributions `integrated jet functions', which are given at NLO by   
\begin{align} 
\label{intJq}
\mc{J}^{\rm JD}_q (M_{\rm JD},\mu) & = 1+ \frac{\as C_F}{2\pi}  \Bigl(  \frac{3}{2} \ln  \frac{\mu^2}{M_{\rm JD}^2} 
+ \ln^2  \frac{\mu^2}{M_{\rm JD}^2}+\frac{7}{2} -\frac{\pi^2}{2}\Bigr), \\
\label{intJg}
\mc{J}^{\rm JD}_g (M_{\rm JD},\mu) & = 1+\frac{\alpha_s}{2\pi}  \Bigl[C_A \Bigl( \ln^2 \frac{\mu^2}{M_{\rm JD}^2} +\frac{67}{18} -\frac{\pi^2}{2}
\Bigr) -\frac{5}{9} n_f +\frac{\beta_0}{2} \ln \frac{\mu^2}{M_{\rm JD}^2}\Bigr]\ .
\end{align}
In the following, $\mc{J}^{\rm JD,(1)}_k$ denotes the $\mO(\as)$ term of $\mc{J}^{\rm JD}_k$.

\begin{figure}[h]
\begin{center}
\includegraphics[width=12cm]{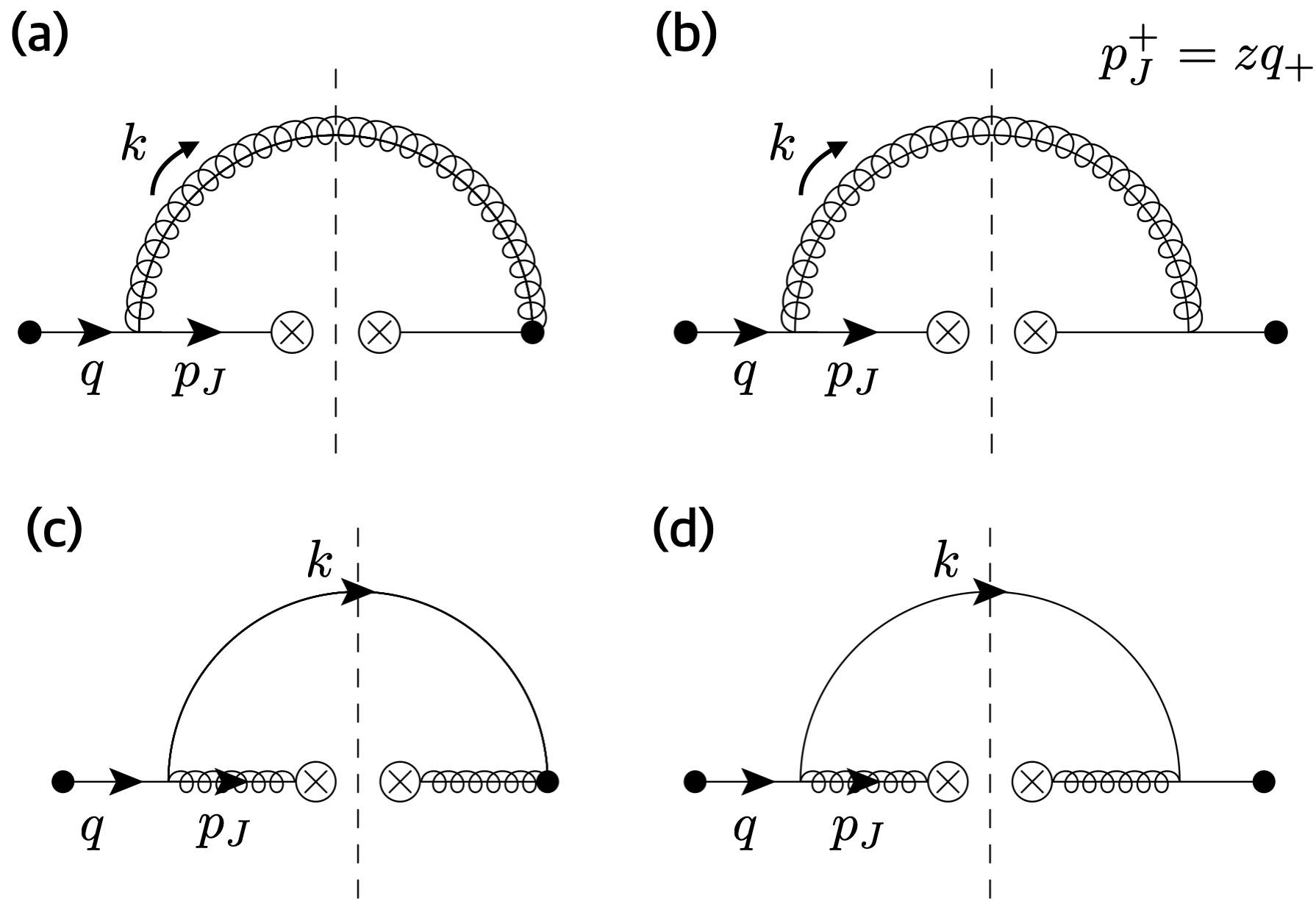}
\end{center}
\vspace{-0.8cm}
\caption{\label{qprocess} \baselineskip 3.5ex
One-loop real diagrams for computing the FFJs for the processes initiated by a quark. Diagrams (a) and (b) are for the process $q\to J_q$, and diagrams (c) and (d) are for the process $q\to J_g$. Dashed lines denote the unitarity cut.
}
\end{figure}
 
The real emission diagrams for obtaining the FFJ in the $q \to q$ process are illustrated in Figs.~\ref{qprocess}(a) and \ref{qprocess}(b). 
The corresponding real emission contribution in $D=4-2\eps$ dimensions is written as 
\begin{align} 
\label{mqq} 
\mc{M}_{qq}^R (z,q^2) = \frac{\as C_F}{2\pi} \frac{(\mu^2 e^{\gamma_E})^{\eps}}{\Gamma(1-\eps)} \frac{1}{(q^2)^{1+\eps}}
&\Bigl\{
\Bigl( \frac{2z}{1-z} + (1-\eps) (1-z) \Bigr) z^{-\eps}(1-z)^{-\eps} \\
& - \delta(1-z) \Bigl[2\int^{\infty}_0 \frac{dx}{x^{1+\eps}}\Bigr]  \Bigr\}\ , 
\nnb
\end{align}
where the second term is the contribution from the zero-bin subtraction~\cite{Manohar:2006nz} which removes the soft contribution in the limit $z\to 1$. 

From Eq.~\eqref{mqq}, the `out-jet' contribution is obtained by integrating over $q^2$ from $M_{\rm JD}^2$ to infinity. Since the first term in the curly brackets in Eq.~\eqref{mqq} involves the soft IR divergence as $z \to 1$, we isolate it in the term proportional to $\delta(1-z)$ using the plus distribution, 
\be 
f(z) = \delta(1-z) \int^1_0 dz' f(z') + [f(z)]_+\ . 
\ee 
Then the isolated soft divergence is cancelled by the contribution from the zero-bin subtraction.   
As a result, the out-jet contribution to the FFJ becomes IR finite and it has only ultraviolet (UV) divergences. After removing the UV divergences, we obtain the out-jet contribution as 
\begin{align} 
\mc{M}_{qq}^{\rm out} (z,M_{\rm JD},\mu) &= \int^{\infty}_{M_{\rm JD}^2} dq^2\mc{M}_{qq}^R (z,q^2) \nnb \\
\label{Mqqout}
&= - \mc{J}^{\rm JD,(1)}_q (M_{\rm JD},\mu) \cdot \delta(1-z) + \frac{\as C_F}{2\pi}\Bigl[\frac{1+z^2}{1-z}\ln\frac{\mu^2}{M_{\rm JD}^2z(1-z)}-(1-z) \Bigr]_+\ .
\end{align}
Here the term with $\delta(1-z)$ is the same as the in-jet contribution but with the opposite sign. Therefore, combining Eq.~\eqref{Mqqout} with the in-jet contribution we obtain 
the NLO result as  
\begin{align} 
D^{\rm JD}_{J_q/q} (z,M_{\rm JD},\mu) & = \delta(1-z) \Bigl[1+\mc{J}_q^{\rm JD,(1)} (M_{\rm JD},\mu)\Bigr] + \mc{M}_{qq}^{\rm out} (z,M_{\rm JD},\mu) \nnb \\
\label{DJqq} 
& = \delta(1-z) + \frac{\as C_F}{2\pi}\Bigl[\frac{1+z^2}{1-z}\ln\frac{\mu^2}{M_{\rm JD}^2z(1-z)}-(1-z) \Bigr]_+\ .
\end{align}

The contribution of the real emission diagrams in Figs.~\ref{qprocess}(c) and \ref{qprocess}(d) to the FFJ in the $q\to g$ process is given by  
\be
\label{mqg} 
\mc{M}_{qg}^R (z,q^2) = \frac{\as C_F}{2\pi} \frac{(\mu^2 e^{\gamma_E})^{\eps}}{\Gamma(1-\eps)} \frac{z^{-\eps}(1-z)^{-\eps}}{(q^2)^{1+\eps}}
\Bigl( \frac{2(1-z)}{z} + (1-\eps) z \Bigr). 
\ee
The out-jet contribution is obtained by integrating $\mc{M}_{qg}^R (z,q^2)$ over $q^2$ from 
$M_{\rm JD}^2$ to infinity. The result has only the UV divergence as $q^2 \to \infty$ and directly gives the FFJ for $q\to g$. Removing the UV divergence, we obtain 
\begin{align} 
D^{\rm JD}_{J_g/q} (z,M_{\rm JD},\mu) & = \int^{\infty}_{M_{\rm JD}^2} dq^2\mc{M}_{qg}^R (z,q^2) \nnb \\
\label{DJgq}
&= \frac{\as C_F}{2\pi} \Bigl(\ln \frac{\mu^2}{M_{\rm JD}^2 z(1-z)} \frac{1+(1-z)^2}{z}-z \Bigr)\ .
\end{align} 

\begin{figure}[h]
\begin{center}
\includegraphics[width=16cm]{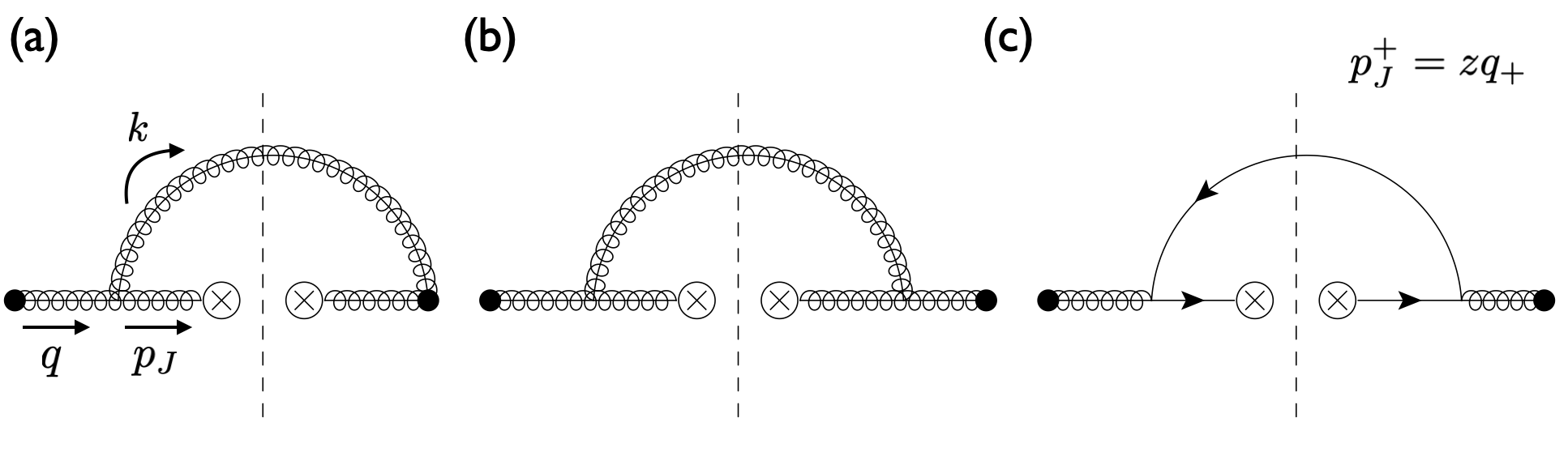}
\end{center}
\vspace{-0.8cm}
\caption{\label{gprocess} \baselineskip 3.5ex
One-loop real diagrams for computing the FFJs for the processes initiated by a gluon. Diagrams (a) and (b) are for the process $g \to J_g$ and diagram (c) for the process $g \to J_q$.
}
\end{figure}

In the same way as for Eqs.~\eqref{DJqq} and \eqref{DJgq}, we compute the gluon-initiated processes illustrated in Fig.~\ref{gprocess}. The results at NLO are 
\begin{align} 
\label{DJgg}
D_{J_g/g}^{\rm JD} (z,M_{\rm JD},\mu) &= \delta(1-z) + \frac{\as C_A}{2\pi} \Bigl\{ 
\delta(1-z) \Bigl[\frac{\beta_0}{2C_A} \ln \frac{\mu^2}{M_{\rm JD}^2} + \frac{67}{18} - \frac{5n_f}{9C_A} - \frac{\pi^2}{3} \Bigr] \\
&~~~~~ +\ln\frac{\mu^2}{M_{\rm JD}^2} \Bigl[\frac{2z}{(1-z)_+} + \frac{2(1-z)}{z}+2z(1-z)\Bigr] -\frac{2z\ln z}{(1-z)_+} \nnb \\
&~~~~~ -2z \Bigl(\frac{\ln(1-z)}{1-z}\Bigr)_+ - 2\ln z(1-z) \Bigl(\frac{1-z}{z}+z(1-z)\Bigr) \Bigr\}\ , \nnb \\
\label{DJqg}
D_{J_q/g}^{\rm JD} (z,M_{\rm JD},\mu) &= \frac{\as T_R}{2\pi} \Bigl[\ln\frac{\mu^2}{M_{\rm JD}^2 z(1-z)}(z^2+(1-z)^2) -2z(1-z) \Bigr]\ .
\end{align}

Since it is experimentally difficult to observe flavor-specific jets such as $J_q$ or $J_g$, it is useful to introduce semi-inclusive FFJs combining $J_q$ and $J_g$ as 
\begin{align} 
\label{DJq}
D_{J/q}^{\rm JD} (z,M_{\rm JD},\mu) &= D_{J_q/q}^{\rm JD} (z,M_{\rm JD},\mu) + D_{J_g/q}^{\rm JD} (z,M_{\rm JD},\mu), \\
\label{DJg} 
D_{J/g}^{\rm JD} (z,M_{\rm JD},\mu) &= D_{J_g/g}^{\rm JD} (z,M_{\rm JD},\mu) + 2 n_f D_{J_q/g}^{\rm JD} (z,M_{\rm JD},\mu).  
\end{align}
From Eqs.~\eqref{DJqq}, \eqref{DJgq}, \eqref{DJgg}, and \eqref{DJqg}, it is easy to see that these FFJs satisfy the DGLAP evolution, 
\be
\frac{d}{d\ln\mu} D^{\rm JD}_{J/i} (x,M_{\rm JD},\mu) = \sum_k \frac{\as(\mu)}{\pi} \int^1_x \frac{dz}{z} P_{ki}(z) D^{\rm JD}_{J/k}\Bigl(\frac{x}{z},M_{\rm JD},\mu\Bigr),~~~(i,k=q,\bar{q},g).
\ee
Here $P_{ki}$ are the leading splitting kernels for $i\to k$ processes and are given by 
\bea 
\label{pqq}
P_{qq}(z) &=& C_F \Bigl[\frac{3}{2}\delta(1-z) + \frac{1+z^2}{(1-z)_+} \Bigr], \\
\label{pgq}
P_{gq}(z) &=& C_F \Bigl[\frac{1+(1-z)^2}{z}\Bigr], \\
\label{pqg}
P_{qg}(z) &=& T_R \Bigl[z^2+(1-z)^2\Bigr], \\
\label{pgg}
P_{gg}(z) &=& \frac{\beta_0}{2}\delta(1-z)+2C_A\Bigl[\frac{z}{(1-z)_+}+\frac{1-z}{z}+z(1-z)\Bigr]\ . 
\eea
We have also explicitly checked the momentum sum rule, 
\be
\int^1_0 dz z D^{\rm JD}_{J/q} = \int^1_0 dz z D^{\rm JD}_{J/g} = 1. 
\ee

\section{The fragmentation function to the JADE jet in the large $z$ region}
\label{sec:largez} 

\subsection{Refactorization of the JADE FFJ in the large $z$ region} 

In the large $z$ region, where the jet carries most of the energy of the mother parton, only soft gluons can be radiated outside the jet, while collinear radiations are allowed only inside the jet. 
In this case, following the approach in Ref.~\cite{Dai:2017dpc}, the FFJ can be further factorized into collinear and soft parts. The former is the integrated jet function in Eqs.~\eqref{intJq} and \eqref{intJg}, which is proportional to $\delta(1-z)$, and the latter is described by the soft function. For example, when a quark initiates the jet, the soft function is defined as 
\begin{align}
S_q^{\JD} (z,M_{\rm JD},\mu) &= \int dk_- \sum_{X_{s}} \frac{1}{N_c} \mr{Tr} \langle 0 | Y_{\n}^{\dagger}Y_n |X_{s} \rangle \nnb \\
\label{softq}
&~~~\times \langle X_{s} | \delta\Bigl(1-z + \Theta_{\rm JD}(k_-)\cdot \frac{i\partial_+}{p_J^+} \Bigr) \delta(k_- + i\partial_-)Y_n^{\dagger}Y_{\n}|0\rangle\ ,
\end{align} 
where $\Theta_{\rm JD}$ is the step function defined as $\Theta_{\rm JD}(k_-) \equiv \Theta(k_- -M_{\rm JD}^2/p_J^+)$, so that only soft gluon radiations outside the jet contribute to the region $z<1$. 
$Y_n~(Y_{\n})$ is the soft Wilson line decoupled from the $n~(\n)$-collinear field at leading power in SCET. 
The soft function for the gluon-initiated process, $S_g^{\JD}$, is defined similarly with the soft Wilson lines in the adjoint representation. 

Taking into account the constraint from $\Theta_{\rm JD} (k_-)$, we obtain the NLO results 
\begin{align} 
S_{k=q,g}^{\JD} (z,M_{\rm JD},\mu) &= \delta(1-z)+ \frac{\as C_k}{\pi} \Bigl\{-\delta(1-z) \Bigl(\frac{1}{2}\ln^2\frac{\mu^2}{M_{\rm JD}^2} - \frac{\pi^2}{12} \Bigr) \nnb \\
\label{Snlo} 
&~~~ +\Bigl[\frac{1}{1-z}\ln\frac{\mu^2}{M_{\rm JD}^2(1-z)}\Bigr]_+ \Bigr\}\ ,  
\end{align} 
where $C_{k=q} = C_F$ and $C_{k=g} = C_A$. The result after the Mellin transform is given by 
\begin{align} 
\label{SnloM} 
\tilde{S}_k^{\JD} (N,M_{\rm JD},\mu)  = \int^1_0 dz z^{N-1} S_{k}^{\JD} (z,M_{\rm JD},\mu) 
 = 1- \frac{\as C_k}{2\pi} \ln^2 \frac{\mu^2\bar{N}}{M_{\rm JD}^2}\ ,  
\end{align} 
where $\bar{N} \equiv N e^{\gamma_E}$. 

Note that the flavor-changing contributions, i.e., $D_{J_g/q}^{\rm JD}$ in Eq.~\eqref{DJgq} and $D_{J_q/g}^{\rm JD}$ in Eq.~\eqref{DJqg}, are power suppressed as $z\to 1$. Therefore, in the large $z$ region, the JADE FFJs are factorized as 
\be
\label{factFFJ} 
D_{J/k=q,g}^{\rm JD} (z\to 1,M_{\rm JD},\mu) = \mc{J}_k^{\rm JD} (M_{\rm JD},\mu) S_k^{\rm JD} (z,M_{\rm JD},\mu). 
\ee
It is easy to check that the product of $\mc{J}_k^{\rm JD}$ and $S_k^{\JD}$ at fixed order in $\as$ coincides with Eqs.~\eqref{DJqq} and \eqref{DJgg} in the limit $z\to 1$. Since the two functions involve different scales, the scale separation is indispensable in the large $z$ region. Evolving $\mJ_k^{\JD}$ and $S_k^{\JD}$ to their characteristic scales $\mu_c \sim M_{\JD}$ and $\mu_s \sim M_{\JD}\sqrt{1-z}$, respectively, we can simultaneously resum the large logarithms of $\mu/M_{\rm JD}$ and $1-z$, where $\mu \gg M_{\rm JD}$ is an arbitrary hard scale. 

\subsection{Naive JADE jet production in $e^+e^-$ annihilation near threshold} 
\label{sec:naive}

When a JADE jet is produced in $e^+e^-$ annihilation near threshold, where the jet carries nearly the maximal energy $Q/2$  
($Q$ is the center-of-mass energy), the factorization theorem for the cross section is given by 
\begin{align} 
\label{facincl} 
\frac{1}{\sigma_0} \frac{d\sigma_{\rm JD}}{dz} = H(Q,\mu) \mc{J}_q^{\rm JD} (M_{\rm JD},\mu) \int^1_z \frac{dx}{x} J_Q (z/x,Q,\mu) S_q^{\rm JD} (x,M_{\rm JD},\mu),  
\end{align} 
where $\sigma_0$ is the Born cross section for $e^+e^- \to q\bar{q}$, $H(Q,\mu)$ is the hard function obtained by integrating out the hard modes with $p^2 \sim Q^2$, and $J_Q (z,Q,\mu)$ is the inclusive jet function in the direction opposite to the JADE jet, with invariant mass $\sim Q\sqrt{1-z}$. At NLO in $\as$, they are given by 
\begin{align} 
H(Q,\mu) &=1+\frac{\as C_F}{2\pi} \Bigl(-\ln^2 \frac{\mu^2}{Q^2} -3 \ln\frac{\mu^2}{Q^2} -8+\frac{7\pi^2}{6} \Bigr)\ , \nnb \\
J_Q (z,Q,\mu) &=\delta(1-z)+ \frac{\as C_F}{2\pi} \Biggl\{\delta(1-z) \Bigl(\ln^2 \frac{\mu^2}{Q^2} +\frac{3}{2} \ln\frac{\mu^2}{Q^2}+\frac{7}{2}-\frac{\pi^2}{2} \Bigr) \\ 
&\hspace{2.5cm} - \Bigl[\frac{1}{1-z} \Bigl(\frac{3}{2} +2 \ln\frac{\mu^2}{Q^2(1-z)} \Bigr) \Bigr]_+\Biggr\}\ . \nnb
\end{align} 

The one-loop anomalous dimensions of the factorized functions in Eq.~\eqref{facincl}, defined by $df/d\ln\mu = \gamma_f \otimes f$ (a convolution in $z$ for $J_Q$ and $S_q^{\JD}$, and a simple product for $H$ and $\mJ_q^{\JD}$), are given by 
\begin{align} 
\gamma_H &= \frac{\as C_F}{2\pi} \Bigl(-4 \ln \frac{\mu^2}{Q^2} - 6 \Bigr), \\
\gamma_{J_Q} &= \frac{\as C_F}{2\pi} \Bigl[\delta(1-z) \Bigl(4 \ln\frac{\mu^2}{Q^2} + 3\Bigr) - \frac{4}{(1-z)_+} \Bigr]\ , \\ 
\gamma_{\mJ_q}^{\JD} &= \frac{\as C_F}{2\pi} \Bigl(4 \ln \frac{\mu^2}{M_{\rm JD}^2} + 3 \Bigr), \\
\gamma_{S_q}^{\JD} &= \frac{\as C_F}{2\pi} \Bigl[-4 \ln\frac{\mu^2}{M_{\rm JD}^2}\,\delta(1-z) + \frac{4}{(1-z)_+} \Bigr]\ .
\end{align}
The anomalous dimensions satisfy $\gamma_H+\gamma_{J_Q}+\gamma_{\mJ_q}^{\JD}+\gamma_{S_q}^{\JD} =0$, which guarantees the scale independence of the jet cross section. In order to resum the large logarithms in Eq.~\eqref{facincl}, we evolve the factorized functions from their own characteristic scales, where the logarithms are minimized, using the anomalous dimensions. For $H$ and $J_Q$, the scales are given by $\mu_h \sim Q$ and $\mu_{j_Q} \sim Q\sqrt{1-z}$, respectively.   

The coefficients of the logarithms in the anomalous dimensions and of the plus functions are proportional to the cusp anomalous dimension~\cite{Korchemsky:1987wg,Korchemskaya:1992je}. Using this, we can systematically resum the large logarithms of the jet cross section to NLL accuracy, which resums all powers of the single logarithms as well as the double logarithms ($\as L^2$). After the resummation, we obtain
\begin{align} 
\frac{1}{\sigma_0} \frac{d\sigma_{\JD}}{dz} &= \exp \bigl[\mM(\mu_h,\mu_{j_Q},\mu_{c}, \mu_{s})\bigr] 
H(Q,\mu_h) \mc{J}_q^{\rm JD} (M_{\rm JD},\mu_c) \nnb \\
\label{njxs}
&\times \tilde{J}_Q \bigl[\ln\frac{\mu_{j_Q}^2}{Q^2} - \partial_{\eta}\bigr]
\tilde{S}^{\JD}_q \bigl[\ln\frac{\mu_{s}^2}{M_{\JD}^2} - \partial_{\eta}\bigr] \frac{e^{-\gamma_E \eta}}{\Gamma(\eta)} (1-z)^{-1+\eta}\ , 
\end{align}
where the exponent resumming the large logarithms is given by 
\begin{align} 
\mM(\mu_h,\mu_{j_Q},\mu_{c}, \mu_{s}) &= 4 S_{\Gamma} (\mu_h,\mu_{j_Q})- 4S_{\Gamma} (\mu_c,\mu_s) + 2\ln\frac{\mu_h^2}{Q^2} a_{\Gamma} (\mu_h,\mu_{j_Q}) \\
&\hspace{-1.5cm} -2\ln\frac{\mu_c^2}{M_{\JD}^2}  a_{\Gamma} (\mu_c,\mu_s) -\frac{C_F}{\beta_0} \Bigl(3\ln \frac{\as(\mu_h)}{\as(\mu_{j_Q})} + 3\ln \frac{\as(\mu_h)}{\as(\mu_c)}\Bigr)\ .  \nnb 
\end{align}
Here the evolution factors for the cusp anomalous dimension $\Gamma_C^q (\as)$ are defined as 
\begin{align} 
S_{\Gamma} (\mu_1,\mu_2) &= \int^{\mu_1}_{\mu_2} \frac{d\mu}{\mu} \Gamma_C^q (\as(\mu)) \ln \frac{\mu}{\mu_1}\ ,  \\
a_{\Gamma} (\mu_1,\mu_2) &= \int^{\mu_1}_{\mu_2} \frac{d\mu}{\mu} \Gamma_C^q (\as (\mu)).
\end{align}
To NLL accuracy we need the cusp anomalous dimension to two loops, 
\begin{align}
\Gamma_C^q (\as) &= \Gamma_0 \frac{\as}{4\pi} + \Gamma_1 \Bigl(\frac{\as}{4\pi}\Bigr)^2 + \cdots, \nnb \\
\label{cusp}
\Gamma_0 &= 4C_F,~~~\Gamma_1 = 4C_F\Bigl[\Bigl(\frac{67}{9}-\frac{\pi^2}{3}\Bigr)C_A - \frac{10}{9}n_f\Bigr]\ .
\end{align}

In Eq.~\eqref{njxs}, the evolution parameter $\eta$ is given by $\eta= 2a_{\Gamma}(\mu_{j_Q},\mu_s)$. It is positive since $\mu_{j_Q}(\sim Q\sqrt{1-z}) \gg \mu_s(\sim M_{\JD}\sqrt{1-z})$. 
$\tilde{J}_Q$ and $\tilde{S}_q^{\JD}$ are the Mellin transforms of $J_Q$ and $S_q^{\JD}$. At NLO in $\as$, they are given by 
\begin{align} 
\tilde{J}_Q [L] &= 1+ \frac{\as C_F}{2\pi} \Bigl(\frac{7}{2}-\frac{\pi^2}{3} + \frac{3}{2} L+L^2\Bigr), \\
\tilde{S}_q^{\JD} [L] &=  1-\frac{\as C_F}{2\pi}L^2, 
\end{align} 
where $L$ denotes the logarithmic argument.  
 
\section{The JADE jet fragmentation function inside the $\rm{k_T}$-type jet}
\label{sec:JFF}

As discussed in the Introduction, the JADE algorithm alone merges soft partons into a jet even when they are separated
by a large angle, so that the JADE jet has no definite angular size and is not well suited to measurements, in particular
at hadron colliders. On the other hand, the $\rm{k_T}$-type jet with the radius $R$ is experimentally well established
and its production is systematically described by the FFJ, but its substructure is not directly characterized by an
invariant mass scale. Combining the two algorithms retains the advantages of both: we first cluster a $\rm{k_T}$-type
jet with the radius $R$ and energy $E_J$, and then recluster its constituents using the JADE algorithm with the maximal
invariant mass $M_{\rm JD}$. The $\rm{k_T}$-type jet confines the radiation within the angle $R$, hence removes the wide-angle
soft radiation that is problematic for the JADE algorithm, while the reclustered JADE jet probes the collinear core of the jet
with the invariant mass less than $M_{\rm JD}$. Such a subjet is a natural object for identifying the hadronic decay products
of a boosted heavy particle or the hard prong inside a QCD jet.

\enlargethispage{2\baselineskip}
This procedure is also attractive from the theoretical point of view. The energy fraction $z$ of the JADE jet over the
$\rm{k_T}$-type jet is described by the JADE jet fragmentation function (JFF) $\Phi^{\rm JD}_{J_l}(z,E_JR,M_{\rm JD})$ in
Eq.~\eqref{facsubJADE}. In contrast to the JFF for a hadron, which requires the nonperturbative fragmentation function,
the JADE JFF is IR finite and fully calculable in perturbation theory as long as $M_{\rm JD}\gg\Lambda_{\rm QCD}$, and it is scale
invariant, so that it is decoupled from the production of the $\rm{k_T}$-type jet. Furthermore, it depends on the two
adjustable parameters $R$ and $M_{\rm JD}$ only through the ratio $b=M_{\rm JD}^2/(\EJR)$. When $b$ is small, large logarithms of
$b$ appear, and we show that they can be resummed through the factorization of the JADE JFF into the hard-collinear,
collinear, and collinear-soft (csoft)~\cite{Bauer:2011uc,Procura:2014cba,Becher:2015hka,Chien:2015cka} functions. In this section we first review the JFF for a hadron inside the
$\rm{k_T}$-type jet in order to set up the framework, then compute the JADE JFF at NLO, and finally consider its
factorization in the region $1-z\sim b\ll1$. For simplicity we consider the quark-initiated jet $J_q$ and the
$q\to q$ channel, where the observed object carries the energy fraction $z$ of $J_q$.

\subsection{Jet fragmentation function inside the $\rm{k_T}$-type jet}
\label{sec:hadron}

\subsubsection{One-loop result}

For a collinear splitting $q\to q(z)+g(1-z)$ with the relative transverse momentum $\mathbf{k}_{\perp}$, the two
partons are clustered into the same $\rm{k_T}$-type jet when
\be
\label{kTcond}
\kp < z^2(1-z)^2\EJR .
\ee
At one loop, the unnormalized JFF for finding the quark with momentum fraction $z$ inside $J_q$ is given by
\begin{align}
\label{Mtil}
\tilde{M}^{(1)}_{q/J_q}(z,E_JR,\mu) &= \mc{J}_q^{\rm k_T,(1)}(E_JR,\mu)\,\delta(1-z) \\
&+\frac{\as C_F}{2\pi}\frac{(\mu^2e^{\gamma_E})^{\eps}}{\Gamma(1-\eps)}
\Biggl[\Bigl(\frac{2z}{1-z}+(1-\eps)(1-z)\Bigr)\int_0^{z^2(1-z)^2\EJR}\!\!d\kp\,(\kp)^{-1-\eps}\Biggr]_+ , \nnb
\end{align}
where $\mc{J}_q^{\rm k_T,(1)}$ is the one-loop integrated jet function for the $\rm{k_T}$-type jet~\cite{Ellis:2010rwa,Cheung:2009sg,Chay:2015ila}, i.e., the virtual
contribution plus the real contribution integrated over the full in-jet phase space of Eq.~\eqref{kTcond}. Its bare result is
\be
\label{intJkT}
\mc{J}_q^{\rm k_T,(1)}(E_JR,\mu)=\frac{\as C_F}{2\pi}\Biggl[\frac{1}{\eps^2}
+\frac1\eps\Bigl(\frac32+\ln\frac{\mu^2}{\EJR}\Bigr)+\frac32\ln\frac{\mu^2}{\EJR}
+\frac12\ln^2\frac{\mu^2}{\EJR}+\frac{13}{2}-\frac{3\pi^2}{4}\Biggr],
\ee
where the poles are of UV origin. On the other hand, the $\kp$ integral in Eq.~\eqref{Mtil} is
IR divergent,
\be
\int_0^{z^2(1-z)^2\EJR}d\kp\,(\kp)^{-1-\eps} = -\frac{1}{\IR}\bigl[z^2(1-z)^2\EJR\bigr]^{-\eps}.
\ee

The normalized JFF is obtained by dividing by the integrated jet function,
$M_{q/J_q}=\tilde{M}_{q/J_q}/\mc{J}_q^{\rm k_T}$, which removes the first term of Eq.~\eqref{Mtil} at one loop:
\begin{align}
M_{q/J_q}^{(1)}(z,E_JR,\mu) &= -\frac{\as C_F}{2\pi}\frac{e^{\gamma_E\eps}}{\Gamma(1-\eps)}
\Bigl(\frac{\mu^2}{\EJR}\Bigr)^{\eps}\frac{1}{\eps}
\Biggl[z^{-2\eps}(1-z)^{-2\eps}\Bigl(\frac{2z}{1-z}+(1-\eps)(1-z)\Bigr)\Biggr]_+ \nnb\\
\label{Mnorm}
&= -\frac{\as C_F}{2\pi}\Biggl[\Bigl(\frac{1}{\eps}+\ln\frac{\mu^2}{\EJR}\Bigr)\frac{1+z^2}{1-z}
-\frac{1+z^2}{1-z}\,2\ln\bigl[z(1-z)\bigr]-(1-z)\Biggr]_+ .
\end{align}
The remaining $1/\eps$ pole is the IR divergence, which is to be matched onto the standard
fragmentation function. By construction, $\int_0^1dz\,M^{(1)}_{q/J_q}=0$.

\subsubsection{Factorization structure with the JFF}

Let us consider the inclusive cross section for a hadron $h$ with $x_h=p_h^+/Q$. Writing
$x_h = (p_J^+/Q)\cdot(p_h^+/p_J^+) = x_J\,z$, the cross section can be organized through the jet cross section for $J_k$ as
\begin{align}
\frac{d\sigma}{dx_h} &= \sum_k\int_{x_h}^1\frac{dx_J}{x_J}\Bigl(\frac{d\sigma}{dx_J}\Bigr)_k
D_{h/J_k}\Bigl(\frac{x_h}{x_J}\Bigr) \nnb\\
\label{fachad}
&=\sum_k\Bigl[\sum_i\frac{d\sigma}{dx_i}\otimes D_{J_k/i}\Bigr]\otimes
\Bigl[\sum_l K_{l/J_k}\otimes D_{h/l}\Bigr],
\end{align}
where $d\sigma/dx_i$ is the partonic cross section for the parton $i$, $D_{h/l}$ is the standard fragmentation function,
and $K_{l/J_k}$ is the perturbative kernel of the JFF, $D_{h/J_k}=\sum_l K_{l/J_k}\otimes D_{h/l}$. The first bracket is the jet cross section, Eq.~\eqref{jxs},
and each bracket is separately scale invariant.
On the other hand, the same cross section satisfies the standard factorization
\be
\frac{d\sigma}{dx_h}=\sum_i\frac{d\sigma(\mu)}{dx_i}\otimes D_{h/i}(\mu).
\ee
Comparing it with Eq.~\eqref{fachad}, we find $\sum_k D_{J_k/i}\otimes K_{l/J_k}=\delta_{il}\,\delta(1-z)$, i.e.,
\be
\label{Kinv}
K_{l/J_k} = \bigl(D^{-1}\bigr)_{J_l/k},
\ee
where the inverse is understood in both the flavor and the convolution space~\cite{Dai:2016hzf}. At one loop it reads
$K^{(1)}_{l/J_k}=-D^{(1)}_{J_l/k}$, reflecting that the in-jet region for the JFF and the out-jet region for the FFJ are complementary.

\subsection{JADE JFF inside the $\rm{k_T}$-type jet}
\label{sec:jade}

We now decluster the $\rm{k_T}$-type jet and recluster its constituents with the JADE algorithm following the procedure defined in Sec.~\ref{sec:intro}, and measure
the energy fraction $z$ of the resulting JADE jet $J_{\rm JD}$ instead of a hadron. This gives the JADE JFF
in Eq.~\eqref{facsubJADE}, which we expand as
$\Phi^{\rm JD}_{J_q}=\delta(1-z)+\Phi^{\rm JD,(1)}_{J_q}+\mc{O}(\as^2)$. At one loop the ordering of the recombination is irrelevant.
We first consider the $q\to q$ channel, where the quark carries the energy fraction $z$ of $J_q$, and denote its contribution by $M^{(1)}_{J_{\rm JD}/J_q}$.

\begin{figure}[t]
\begin{center}
\includegraphics[width=16cm]{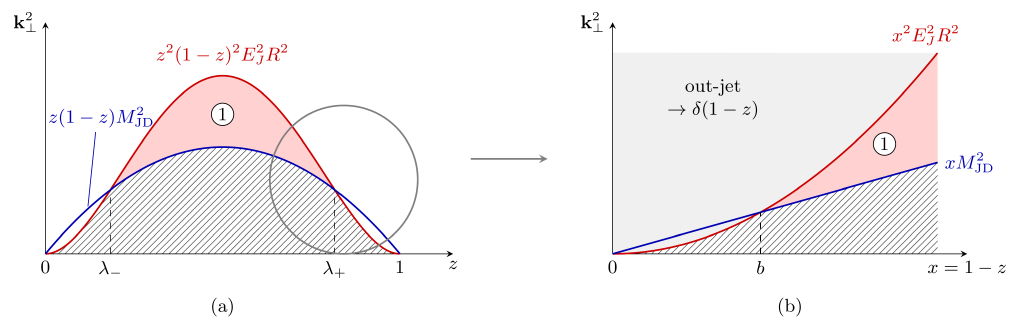}
\end{center}
\vspace{-0.6cm}
\caption{\label{fig:ps} \baselineskip 3.5ex
Phase space of the one-loop real emission. (a) Full range of $z$: the red curve is the
$\rm{k_T}$-type jet boundary $\kp=z^2(1-z)^2\EJR$ and the blue curve is the JADE boundary $\kp=z(1-z)M_{\rm JD}^2$, which
cross at $z=\lambda_\pm$. The region hatched in black is the inside of the JADE jet, where the two partons are merged into a single JADE jet and
contribute to the part with $\delta(1-z)$. In region 1 the partons are inside the $\rm{k_T}$-type jet but are resolved by the JADE algorithm, giving
the $z$ distribution. (b) Magnification of the region near $z=1$ (the circle in (a)) in terms of $x=1-z$, which is relevant for
the csoft function in Sec.~\ref{sec:fact}. The boundaries become $\kp=x^2\EJR$ and $\kp=xM_{\rm JD}^2$, and they cross at
$x=b=M_{\rm JD}^2/(\EJR)$. Again the region hatched in black is the inside of the JADE jet.}
\end{figure}

\subsubsection{Phase space}

Two partons are merged by the JADE algorithm when their invariant mass is smaller than $M_{\rm JD}$,
$\kp/[z(1-z)]<M_{\rm JD}^2$, i.e.,
\be
\label{JDcond}
\kp< z(1-z)M_{\rm JD}^2 .
\ee
Together with the constraint for the $\rm{k_T}$-type jet, Eq.~\eqref{kTcond}, the phase space is shown in
Fig.~\ref{fig:ps}(a). The two boundaries cross when $z^2(1-z)^2\EJR=z(1-z)M_{\rm JD}^2$:
\be
\label{lambdapm}
z^2-z+b=0,~~~ b\equiv\frac{M_{\rm JD}^2}{\EJR}
~~\Longrightarrow~~ z=\frac{1}{2}\bigl(1\pm\sqrt{1-4b}\bigr)\equiv\lambda_\pm ,
\ee
with $\lp+\lm=1$, $\lp\lm=b$, and $\lp-\lm=\sqrt{1-4b}$. If $b>1/4$, the JADE boundary lies entirely above the $\rm{k_T}$
boundary and the JADE jet coincides with the $\rm{k_T}$-type jet. For $z<\lm$ or $z>\lp$ every emission inside the
$\rm{k_T}$-type jet is also merged by the JADE algorithm. For $\lm<z<\lp$ there is region 1,
\be
z(1-z)M_{\rm JD}^2<\kp<z^2(1-z)^2\EJR ,
\ee
where the emission is inside the $\rm{k_T}$-type jet but is not merged into the JADE jet.

\subsubsection{One-loop result}

The integrated jet function $\mc{J}_q^{\rm k_T}$ consists of the virtual contribution and the real contribution over the whole region
below the red curve in Fig.~\ref{fig:ps}(a). For the JADE JFF the contribution of region 1 has to be moved from
the part with $\delta(1-z)$ to the $z$ distribution. Therefore the unnormalized JADE JFF is
\begin{align}
\tilde{M}^{(1)}_{J_{\rm JD}/J_q}(z) &= \delta(1-z)\Bigl[\mc{J}_q^{\rm k_T,(1)}(E_JR,\mu)-I_1\Bigr] \nnb\\
\label{MtilJD}
&\quad+\frac{\as C_F}{2\pi}\frac{(\mu^2e^{\gamma_E})^{\eps}}{\Gamma(1-\eps)}
\Bigl(\frac{2z}{1-z}+(1-\eps)(1-z)\Bigr)\int_{z(1-z)M_{\rm JD}^2}^{z^2(1-z)^2\EJR}\!\!d\kp\,(\kp)^{-1-\eps} ,
\end{align}
where the second term has the support $\lm<z<\lp$ and
\be
\label{I1}
I_1 = \frac{\as C_F}{2\pi}\int_{\lm}^{\lp}dz\,\frac{1+z^2}{1-z}\,\ln\frac{z(1-z)\EJR}{M_{\rm JD}^2} .
\ee
Since the $\kp$ integral in region 1 is finite, we can set $\eps\to0$. The normalized result at one loop is
\begin{align}
M^{(1)}_{J_{\rm JD}/J_q}(z,E_JR,M_{\rm JD}) &= \tilde{M}^{(1)}_{J_{\rm JD}/J_q}-\mc{J}_q^{\rm k_T,(1)}(E_JR,\mu)\,\delta(1-z) \nnb\\
&=\frac{\as C_F}{2\pi}\Biggl\{-\delta(1-z)\int_{\lm}^{\lp}dz'\,\frac{1+z'^2}{1-z'}\ln\frac{z'(1-z')}{b} \nnb\\
\label{MJD}
&\hspace{1.7cm}+\frac{1+z^2}{1-z}\ln\frac{z(1-z)}{b}\,\Theta(z-\lm)\Theta(\lp-z)\Biggr\}.
\end{align}
In contrast to the JFF for a hadron, Eq.~\eqref{Mnorm}, the result is IR finite and independent of $\mu$ at this
order since the small invariant mass $M_{\rm JD}$ regulates the collinear singularity. It depends only on $z$ and
$b$, and satisfies the normalization $\int_0^1dz\,M^{(1)}_{J_{\rm JD}/J_q}=0$. Also, since $\lp<1$, the distribution has
no singularity at $z=1$ and no plus prescription is needed. Instead the logarithm vanishes at the endpoints $z=\lambda_\pm$.

Equation~\eqref{MJD} is the distribution of the quark energy fraction when the gluon is resolved. According to the procedure in Sec.~\ref{sec:intro},
when the two partons are resolved, the softer one is removed and the harder one becomes the JADE jet, which can be either the quark or the gluon.
Hence the JADE jet has $z>1/2$, and adding the $q\to g$ channel, which is obtained by $z\to 1-z$ in the splitting function, we have
\begin{align}
\Phi^{\rm JD,(1)}_{J_q}(z,E_JR,M_{\rm JD}) &= \frac{\as C_F}{2\pi}\Biggl\{-\delta(1-z)\int_{\lm}^{\lp}dz'\,\frac{1+z'^2}{1-z'}\ln\frac{z'(1-z')}{b} \nnb\\
\label{PhiJD1}
&\hspace{0.6cm}+\Bigl[\frac{1+z^2}{1-z}+\frac{1+(1-z)^2}{z}\Bigr]\ln\frac{z(1-z)}{b}\,\Theta\Bigl(z-\frac12\Bigr)\Theta(\lp-z)\Biggr\}.
\end{align}
The coefficient of $\delta(1-z)$ and the normalization are the same as in Eq.~\eqref{MJD} since the logarithm is symmetric under $z\leftrightarrow 1-z$.
As $z\to1$ the contribution of the $q\to g$ channel is power suppressed, so that Eqs.~\eqref{MJD} and \eqref{PhiJD1} coincide in the large $z$ region considered below.

\subsubsection{The limit $E_JR\gg M_{\rm JD}$}

When $E_JR\gg M_{\rm JD}$, we have $b\ll1$ and
\be
\lambda_\pm=\frac12\bigl(1\pm\sqrt{1-4b}\bigr)\simeq\frac12\bigl[1\pm(1-2b)\bigr],~~~
\lp\simeq1-b,~~ \lm\simeq b\to0 .
\ee
In the limit $z\to1$ with $1-z\sim b$, Eq.~\eqref{PhiJD1} becomes
\begin{align}
\Phi^{\rm JD,(1)}_{J_q} &\simeq \frac{\as C_F}{2\pi}\Biggl\{-\delta(1-z)\int_{0}^{1-b}dz'\,\frac{1+z'^2}{1-z'}
\ln\frac{z'(1-z')}{b}+\frac{2}{1-z}\ln\frac{1-z}{b}\,\Theta(1-z-b)\Biggr\} \nnb\\
\label{MJDlim}
&=\frac{\as C_F}{2\pi}\Biggl[\delta(1-z)\Bigl(-\frac32\ln b-\ln^2b-3+\frac{\pi^2}{3}\Bigr)
+\frac{2}{1-z}\ln\frac{1-z}{b}\,\Theta(1-z-b)\Biggr],
\end{align}
up to corrections of $\mc{O}(b)$. Equation~\eqref{MJDlim} contains the large logarithms $\ln b$ and $\ln^2 b$, which need to be resummed through
the factorization considered below.

\subsection{Factorization of the JADE JFF in the region $1-z\sim M_{\rm JD}^2/(\EJR)\ll1$}
\label{sec:fact}

\subsubsection{Modes and the factorized form}

In the region $1-z\sim b\ll1$ the JADE jet carries almost all the energy of the $\rm{k_T}$-type jet, and the
radiation resolved by the JADE algorithm is soft with the energy fraction $x=1-z\sim b$. The phase space near $z=1$ is shown
in Fig.~\ref{fig:ps}(b): the $\rm{k_T}$ boundary becomes $\kp=x^2\EJR$ and the JADE boundary $\kp=xM_{\rm JD}^2$, and they cross
at $x=b$. Here three modes with well-separated scales appear:
\be
\label{modes}
\begin{array}{lll}
\mbox{hard-collinear:} & p_{hc}^{\mu}\sim E_J\,(1,R,R^2), & \mu_{hc}\sim E_JR,\\[3pt]
\mbox{collinear:} & p_{c}^{\mu}\sim E_J\,(1,\sqrt{b}R,bR^2), & \mu_{c}\sim \sqrt{b}E_JR=M_{\rm JD},\\[3pt]
\mbox{csoft:} & k_{cs}^{\mu}\sim bE_J\,(1,R,R^2), & \mu_{cs}\sim bE_JR=\dfrac{M_{\rm JD}^2}{E_JR},
\end{array}
\ee
where the momenta are written as $(p_+,p_{\perp},p_-)$, so that $\mu_{cs}\ll\mu_c\ll\mu_{hc}$ with $\mu_c^2=\mu_{hc}\,\mu_{cs}$.
The csoft mode has the same angular size $\theta\sim R$ as the hard-collinear mode, while its energy is suppressed by $b$.
Hence it resolves the boundary of the $\rm{k_T}$-type jet. It also resolves the JADE boundary since $p_c^+k_{cs}^-\sim bE_J^2R^2=M_{\rm JD}^2$,
i.e., $\kp\sim x^2\EJR\sim xM_{\rm JD}^2$ with $x\sim b$. On the other hand, the collinear mode with the angular size $\theta_c\sim\sqrt{b}R\ll R$
cannot resolve the $\rm{k_T}$ boundary. Therefore the csoft mode is the only one that can resolve both boundaries simultaneously.
Note that the csoft mode is distinguished from the usual soft mode only for $R\ll1$. For $R\sim1$ it becomes the soft mode with
$k^{\mu}\sim bE_J\,(1,1,1)$, as in the case of the hemisphere jet in Sec.~\ref{sec:hemi}. Accordingly, the JADE JFF is factorized as
\be
\label{factJFF}
\Phi^{\rm JD}_{J_q}(z\to1,E_JR,M_{\rm JD})=H_J (E_JR,\mu)\,
\mc{J}_q^{\rm JD}(M_{\rm JD},\mu)\,S^{\rm cs}_q\Bigl(z,\frac{M_{\rm JD}^2}{E_JR},\mu\Bigr),
\ee
where $ H_J \equiv [\mc{J}_q^{\rm k_T}]^{-1}$ is the hard-collinear part that comes from the normalization by the integrated
jet function for the $\rm{k_T}$-type jet, $\mc{J}_q^{\rm JD}$ is the integrated JADE jet function in Eq.~\eqref{intJq}, and $S^{\rm cs}_q$ is the
csoft function. As discussed in Sec.~\ref{sec:intro}, with the reclustering procedure defined there, each csoft emission can be regarded as being
tested against the collinear core independently at the accuracy considered in this paper. This allows us to resum the large logarithms through the
evolution of $S^{\rm cs}_q$ based on its one-loop result.

\subsubsection{One-loop calculation of the csoft function}

For convenience, we write the bare one-loop csoft function as 
\be 
S_q^{\rm cs,(1)}=M_\delta\,\delta(1-z)+M_z, 
\ee
where $M_{\delta}$ is the coefficient of the delta function, which includes the virtual contribution, and $M_z$ is the $z$-distribution part. 
For a csoft gluon with the energy fraction $x$, the eikonal emission probability is
\be
\frac{\as C_F}{\pi}\frac{(\mu^2e^{\gamma_E})^\eps}{\Gamma(1-\eps)}\,\frac{dx}{x}\,d\kp\,(\kp)^{-1-\eps}.
\ee
The real emissions inside the JADE jet (the hatched region in Fig.~\ref{fig:ps}(b)) and outside the $\rm{k_T}$-type jet
both give $z=1$ at leading power, while the emission in region 1 ($x>b$, $xM_{\rm JD}^2<\kp<x^2\EJR$) gives $z<1$.
Since the virtual contribution is scaleless and is equal to the real contribution over the full phase space with the opposite sign,
the coefficient of $\delta(1-z)$ is given by the integral over region 1 with a minus sign:
\begin{align}
M_\delta &= -\frac{\as C_F}{\pi}\frac{(\mu^2e^{\gamma_E})^\eps}{\Gamma(1-\eps)}
\int_b^\infty\frac{dx}{x}\int_{xM_{\rm JD}^2}^{x^2\EJR}d\kp\,(\kp)^{-1-\eps} \nnb\\
&= \frac{\as C_F}{\pi}\frac{(\mu^2e^{\gamma_E})^\eps}{\Gamma(1-\eps)}\frac{1}{\eps}
\int_b^\infty dx\Bigl[x^{-1-2\eps}(\EJR)^{-\eps}-x^{-1-\eps}(M_{\rm JD}^2)^{-\eps}\Bigr] \nnb\\
&= -\frac{\as C_F}{\pi}\frac{e^{\gamma_E\eps}}{\Gamma(1-\eps)}\frac{1}{2\eps^2}
\Bigl(\frac{\mu^2\EJR}{M_{\rm JD}^4}\Bigr)^{\eps} \nnb\\
\label{Mdelta}
&= -\frac{\as C_F}{2\pi}\Bigl(\frac{1}{\eps^2}+\frac1\eps\ln\frac{\mu^2\EJR}{M_{\rm JD}^4}
+\frac12\ln^2\frac{\mu^2\EJR}{M_{\rm JD}^4}-\frac{\pi^2}{12}\Bigr),
\end{align}
where the divergences are of UV origin ($x\to\infty$). The contribution of region 1 at fixed $x=1-z\ge b$ gives the $z$ distribution,
\begin{align}
M_z &= \frac{\as C_F}{\pi}\frac{(\mu^2e^{\gamma_E})^\eps}{\Gamma(1-\eps)}\frac{1}{1-z}
\int_{(1-z)M_{\rm JD}^2}^{(1-z)^2\EJR}d\kp\,(\kp)^{-1-\eps} \nnb\\
\label{Mz}
&= \frac{\as C_F}{\pi}\frac{1}{1-z}\ln\frac{1-z}{b}\,\Theta(1-z-b) + \mc{O}(\eps).
\end{align}
Using $\mu^2\EJR/M_{\rm JD}^4=\mu^2/(M_{\rm JD}^2b)$, the bare one-loop csoft function is 
\be
\label{Scs1}
S_q^{\rm cs,(1)}(z)=\frac{\as C_F}{2\pi}\Biggl[-\delta(1-z)\Bigl(\frac{1}{\eps^2}+\frac1\eps\ln\frac{\mu^2}{M_{\rm JD}^2b}
+\frac12\ln^2\frac{\mu^2}{M_{\rm JD}^2b}-\frac{\pi^2}{12}\Bigr)+\frac{2}{1-z}\ln\frac{1-z}{b}\,\Theta(1-z-b)\Biggr].
\ee
The logarithm is minimized at $\mu_{cs}^2\sim M_{\rm JD}^2b$, i.e., $\mu_{cs}\sim M_{\rm JD}\sqrt b=M_{\rm JD}^2/(E_JR)$.

\subsubsection{Hard-collinear and collinear parts and the consistency check}

The hard-collinear part is the inverse of the integrated jet function for the $\rm{k_T}$-type jet. Its bare one-loop result is
$H_J^{(1)}=-\mc{J}_q^{\rm k_T,(1)}$, where $\mc{J}_q^{\rm k_T,(1)}$ is given in Eq.~\eqref{intJkT}.
The collinear part is the integrated JADE jet function, whose bare one-loop result is 
\be
\label{JMbare}
\mc{J}_q^{\rm JD,(1)}(M_{\rm JD},\mu)=\frac{\as C_F}{2\pi}\Biggl[\frac{2}{\eps^2}
+\frac1\eps\Bigl(\frac32+2\ln\frac{\mu^2}{M_{\rm JD}^2}\Bigr)+\frac32\ln\frac{\mu^2}{M_{\rm JD}^2}
+\ln^2\frac{\mu^2}{M_{\rm JD}^2}+\frac72-\frac{\pi^2}{2}\Biggr].
\ee
The finite part of Eq.~\eqref{JMbare} is the same as Eq.~\eqref{intJq}.
Combining Eqs.~\eqref{intJkT}, \eqref{Scs1}, and \eqref{JMbare}, we find that the $1/\eps^2$ and $1/\eps$ poles and the dependence on $\mu$ all cancel, and we obtain 
\be
\label{sumJFF}
H_J^{(1)}+\mc{J}_q^{\rm JD,(1)}+S_q^{\rm cs,(1)}=\frac{\as C_F}{2\pi}\Biggl[\delta(1-z)\Bigl(-\frac32\ln b-\ln^2b-3
+\frac{\pi^2}{3}\Bigr)+\frac{2}{1-z}\ln\frac{1-z}{b}\,\Theta(1-z-b)\Biggr],
\ee
which exactly reproduces the full one-loop result in the limit $z\to1$, Eq.~\eqref{MJDlim}. This confirms the factorization, Eq.~\eqref{factJFF}, at one loop. The large logarithms of
$b$ in Eq.~\eqref{sumJFF} are now distributed over $H_J$, $\mc{J}_q^{\rm JD}$, and $S^{\rm cs}_q$, each of which depends on a single
scale, $E_JR$, $M_{\rm JD}$, and $M_{\rm JD}^2/(E_JR)$, respectively. Hence the logarithms can be resummed by evolving the three
functions from their own scales to a common factorization scale.

\section{The hemisphere JADE jet cross section}
\label{sec:hemi}

In this section we consider the JADE jet inside the hemisphere jet in $e^+e^-$ annihilation, $e^+e^-\to$ dijet, with the
center-of-mass energy $Q$. We take the jet in the right hemisphere, which carries the large momentum $p_J^+=Q$,
recluster its constituents using the JADE algorithm with the maximal invariant mass $M_{\rm JD}$ following the procedure in
Sec.~\ref{sec:intro}, and consider the distribution of the energy fraction $z$ of the JADE jet over the hemisphere jet.
We call it the hemisphere JADE jet cross section, $(1/\sigma_0)\,d\sigma_{\JD}^{\hm}/dz$. In contrast to the JADE JFF in
Sec.~\ref{sec:JFF}, it is not normalized by the integrated jet function of the mother jet but includes the hard function
for the dijet production. It is also different from the naive JADE jet cross section in Sec.~\ref{sec:naive}, where the
JADE algorithm is applied to the whole event and $z$ is the energy fraction of the JADE jet over $Q/2$.
Throughout this section we denote
\be
b\equiv\frac{M_{\rm JD}^2}{Q^2}\ll1 ,
\ee
and focus on the large $z$ region. We first consider the region $1-z\sim b$, which is described in the same way as the
$\rm{k_T}$-type jet in Sec.~\ref{sec:fact}, and then the region $b\ll1-z\ll1$, where the soft function needs to be
refactorized further.

\subsection{Factorization in the region $1-z\sim b$}
\label{sec:hemi1}

In the large $z$ region the radiation resolved by the JADE algorithm is a soft gluon with $k_+=xQ$, where $x=1-z$.
The gluon is in the right hemisphere when
\be
\label{h:hemicond}
k_+>k_-=\frac{\kp}{k_+}~~\Longrightarrow~~ \kp<x^2Q^2 ,
\ee
and it is merged into the JADE jet when $\kp<xM_{\rm JD}^2$. Therefore the phase space is the same as Fig.~\ref{fig:ps}(b)
with the replacement $E_JR\to Q$, and the one-loop calculation of the soft function is identical to the csoft
function in Eqs.~\eqref{Mdelta} and \eqref{Mz}. The bare one-loop result is
\begin{align}
S_q^{\rm hemi,(1)}(z)&=\frac{\as C_F}{2\pi}\Biggl[-\delta(1-z)\Bigl(\frac{1}{\eps^2}+\frac1\eps\ln\frac{\mu^2}{M_{\rm JD}^2b}
+\frac12\ln^2\frac{\mu^2}{M_{\rm JD}^2b}-\frac{\pi^2}{12}\Bigr) \nnb\\
\label{h:S1}
&\hspace{1.5cm}+\frac{2}{1-z}\ln\frac{1-z}{b}\,\Theta(1-z-b)\Biggr],
\end{align}
and its characteristic scale is $\mu_s\sim M_{\rm JD}\sqrt b=M_{\rm JD}^2/Q$.

In the large $z$ region, the hemisphere JADE jet cross section is factorized as
\be
\label{h:fact}
\frac{1}{\sigma_0}\frac{d\sigma_{\JD}^{\hm}}{dz}
=H_2(Q,\mu)\,\mc{J}_q^{\rm JD}(M_{\rm JD},\mu)\,S_q^{\rm hemi}\Bigl(z,\frac{M_{\rm JD}^2}{Q},\mu\Bigr),
\ee
where $\mc{J}_q^{\rm JD}$ is the integrated JADE jet function in Eq.~\eqref{intJq}, and $H_2$ is the hard function
in the dijet limit, which includes the virtual contribution as well as the radiations into the left hemisphere. At NLO it is given by
\be
\label{h:H2}
H_2(Q,\mu)=1+\frac{\as C_F}{2\pi}\Bigl(-\frac32\ln\frac{\mu^2}{Q^2}-\frac12\ln^2\frac{\mu^2}{Q^2}
-\frac92+\frac{3\pi^2}{4}\Bigr).
\ee
The gluon-initiated contribution to the jet cross section is suppressed at least by $\mO(\as(1-z))$ and is neglected. 
Combining Eqs.~\eqref{intJq}, \eqref{h:S1}, and \eqref{h:H2}, the dependence on $\mu$ cancels and we obtain
\begin{align}
\frac{1}{\sigma_0}\frac{d\sigma_{\JD}^{\hm}}{dz} &=\delta(1-z)+\frac{\as C_F}{2\pi}\Biggl[\delta(1-z)\Bigl(-\frac32\ln b-\ln^2b-1
+\frac{\pi^2}{3}\Bigr) \nnb\\
\label{h:Phi1}
&\hspace{3.2cm}+\frac{2}{1-z}\ln\frac{1-z}{b}\,\Theta(1-z-b)\Biggr],
\end{align}
which has the same form as Eq.~\eqref{sumJFF} except for the constant term. The relevant modes are
\be
\label{h:modes1}
\begin{array}{lll}
\mbox{hard:} & p_h^\mu=(p_+,p_\perp,p_-)\sim Q(1,1,1), & \mu_h\sim Q,\\[2pt]
\mbox{collinear:} & p_c^\mu\sim Q(1,\sqrt b,b), & \mu_c\sim M_{\rm JD},\\[2pt]
\mbox{soft:} & p_s^\mu\sim Q(1-z)(1,1,1)\sim Qb\,(1,1,1), & \mu_s\sim Qb=\dfrac{M_{\rm JD}^2}{Q},
\end{array}
\ee
and the large logarithms of $b$ in Eq.~\eqref{h:Phi1} can be resummed by evolving $H_2$, $\mc{J}_q^{\rm JD}$, and
$S_q^{\rm hemi}$ from their own scales to a common factorization scale.

\subsection{Refactorization of the soft function in the region $b\ll1-z\ll1$}
\label{sec:hemi2}

\subsubsection{Three soft modes}

\begin{figure}[t]
\begin{center}
\includegraphics[width=11cm]{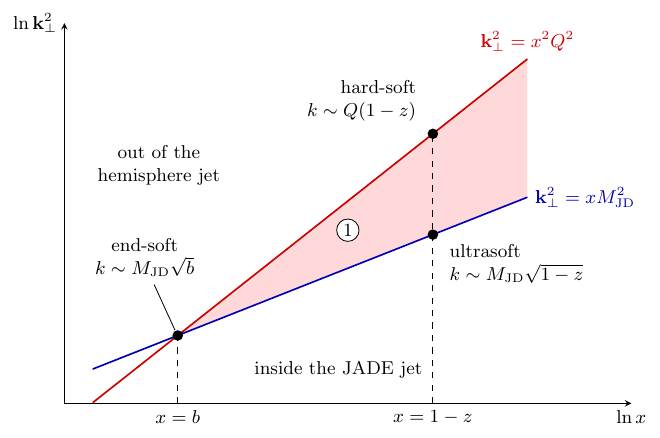}
\end{center}
\vspace{-0.6cm}
\caption{\label{fig:hemiphase} \baselineskip 3.5ex
Schematic phase space of the soft radiation in logarithmic scale, where $x=1-z$ is the energy fraction of the soft
gluon. The red line is the hemisphere jet boundary and the blue line is the JADE boundary, which cross at the point
$x=b$. Region 1 gives the $z$ distribution. For $b\ll1-z\ll1$ the hard-soft and the ultrasoft modes live on the two
boundaries at $x=1-z$, and the end-soft mode lives at the crossing point.}
\end{figure}

When $1-z$ is much larger than $b$ but still small, the soft function in Eq.~\eqref{h:S1} contains an additional
large logarithm $\ln[(1-z)/b]$. In this region the two boundaries at $x=1-z$ are widely separated,
$(1-z)^2Q^2\gg(1-z)M_{\rm JD}^2$, and a single soft mode cannot resolve both. As illustrated in
Fig.~\ref{fig:hemiphase}, we need three soft modes, whose momentum scalings and naive scales are
\be
\label{h:softmodes}
\begin{array}{llll}
\mbox{hard-soft:} & \kp\sim(1-z)^2Q^2, & k_{hs}^\mu\sim Q(1-z)\,(1,1,1), & \mu_{hs}^{\rm naive}\sim Q(1-z),\\[3pt]
\mbox{ultrasoft:} & \kp\sim(1-z)M_{\rm JD}^2, & k_{us}^\mu\sim Q\bigl(1-z,\sqrt{b(1-z)},b\bigr), & \mu_{us}^{\rm naive}\sim M_{\rm JD}\sqrt{1-z},\\[3pt]
\mbox{end-soft:} & \kp\sim b^2Q^2=bM_{\rm JD}^2, & k_{es}^\mu\sim M_{\rm JD}\sqrt{b}\,(1,1,1), & \mu_{es}\sim\dfrac{M_{\rm JD}^2}{Q}.
\end{array}
\ee
The hard-soft mode sits on the hemisphere jet boundary at $x=1-z$ and cannot resolve the JADE boundary, while the
ultrasoft mode sits on the JADE boundary at $x=1-z$ and cannot resolve the hemisphere jet boundary, since it is
collimated along the jet direction with the angle $\theta^2\sim b/(1-z)\ll1$. The end-soft
mode sits at the crossing point $x\sim b$ of the two boundaries. It is the soft mode in Eq.~\eqref{h:modes1} and
cannot resolve the radiation with $x=1-z\gg b$, hence it contributes only to the part with $\delta(1-z)$.
The scales satisfy $\mu_{hs}^{\rm naive}\gg\mu_{us}^{\rm naive}\gg\mu_{es}$ for $1-z\gg b$.
Here the scales of the hard-soft and the ultrasoft modes are called naive since they are read off from the
momentum scaling at the fixed energy fraction $x=1-z$. As we will see below, the actual
characteristic scales are modified by the endpoint constraint $\Theta(1-z-b)$.

\subsubsection{One-loop calculation and the refactorized soft function}

\begin{figure}[t]
\begin{center}
\includegraphics[width=15cm]{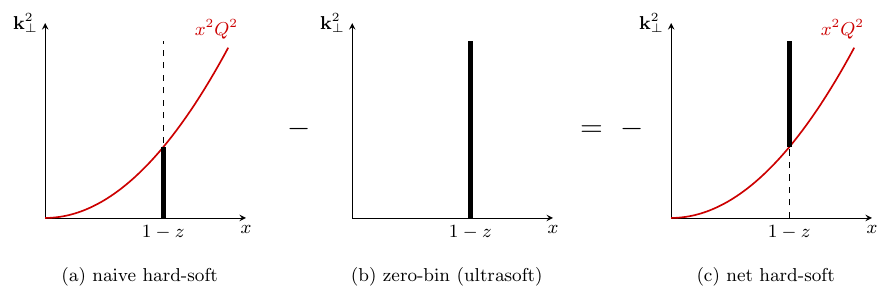}
\end{center}
\vspace{-0.6cm}
\caption{\label{fig:hsphase} \baselineskip 3.5ex
Integration range of $\kp$ (thick line) for the real emission with $x=1-z$ in the
hard-soft function. (a) The naive hard-soft contribution covers the region inside the hemisphere jet,
$\kp<x^2Q^2$. (b) The zero-bin contribution of the ultrasoft
mode covers all $\kp$. (c) After the
zero-bin subtraction the net contribution is the region above the boundary with the negative
sign.}
\end{figure}

Since the hard-soft mode does not see the JADE boundary, its naive real emission with $x=1-z$ covers the whole
region inside the hemisphere jet, $\kp<x^2Q^2$. From this we have to subtract the zero-bin contribution of
the ultrasoft mode, which covers all $\kp$ because the ultrasoft mode cannot resolve the hemisphere jet boundary.
As shown in Fig.~\ref{fig:hsphase}, the net result is the region above the hemisphere jet boundary with the
negative sign:
\be
\label{h:Mhs}
M_{hs}=-\frac{\as C_F}{\pi}\frac{(\mu^2e^{\gamma_E})^\eps}{\Gamma(1-\eps)}\frac{1}{1-z}
\int_{(1-z)^2Q^2}^\infty d\kp\,(\kp)^{-1-\eps}
=-\frac{\as C_F}{\pi}\frac{1}{1-z}\Bigl(\frac1\eps+\ln\frac{\mu^2}{Q^2(1-z)^2}\Bigr).
\ee
The ultrasoft gluon with $x=1-z$ is outside the JADE jet when $\kp>(1-z)M_{\rm JD}^2$ without the upper limit, hence
\be
\label{h:Mus}
M_{us}=\frac{\as C_F}{\pi}\frac{(\mu^2e^{\gamma_E})^\eps}{\Gamma(1-\eps)}\frac{1}{1-z}
\int_{(1-z)M_{\rm JD}^2}^\infty d\kp\,(\kp)^{-1-\eps}
=\frac{\as C_F}{\pi}\frac{1}{1-z}\Bigl(\frac1\eps+\ln\frac{\mu^2}{M_{\rm JD}^2(1-z)}\Bigr).
\ee
The UV poles cancel between Eqs.~\eqref{h:Mhs} and \eqref{h:Mus}, and their sum reproduces the $z$ distribution in
Eq.~\eqref{h:S1}.

Extending these results to the endpoint $1-z=b$ with the constraint $\Theta(1-z-b)$ kept, we refactorize the soft
function as
\be
\label{h:refact}
S_q^{\rm hemi}\Bigl(z,\frac{M_{\rm JD}^2}{Q},\mu\Bigr)=S_E\Bigl(\frac{M_{\rm JD}^2}{Q},\mu\Bigr)\int_z^1\frac{dz'}{z'}\,
S_H(z',Q,\mu)\,S_U\Bigl(\frac{z}{z'},M_{\rm JD},\mu\Bigr),
\ee
where the end-soft, the hard-soft, and the ultrasoft functions at NLO are
\begin{align}
\label{h:SE}
S_E\Bigl(\frac{M_{\rm JD}^2}{Q},\mu\Bigr)&=1-\frac{\as C_F}{2\pi}\Bigl(\frac12\ln^2\frac{\mu^2Q^2}{M_{\rm JD}^4}-\frac{\pi^2}{12}\Bigr),\\
\label{h:SH}
S_H(z,Q,\mu)&=\delta(1-z)-\frac{\as C_F}{\pi}\frac{1}{1-z}\ln\frac{\mu^2}{Q^2(1-z)^2}\,\Theta(1-z-b),\\
\label{h:SU}
S_U(z,M_{\rm JD},\mu)&=\delta(1-z)+\frac{\as C_F}{\pi}\frac{1}{1-z}\ln\frac{\mu^2}{M_{\rm JD}^2(1-z)}\,\Theta(1-z-b).
\end{align}
Apart from the constraint $\Theta(1-z-b)$, the $z$ distribution of $S_U$ is the same as that of the soft function
$S_q^{\JD}$ in Eq.~\eqref{Snlo}. The leading anomalous dimensions are
\begin{align}
\gamma_{H_2}&=-\frac{\as C_F}{2\pi}\Bigl(2\ln\frac{\mu^2}{Q^2}+3\Bigr),~~~
\gamma_{\mJ_q}^{\JD}=\frac{\as C_F}{2\pi}\Bigl(4\ln\frac{\mu^2}{M_{\rm JD}^2}+3\Bigr),~~~
\gamma_{S_E}=-\frac{\as C_F}{\pi}\ln\frac{\mu^2Q^2}{M_{\rm JD}^4}, \nnb\\
\label{h:gz}
\gamma_{S_H}(z)&=-\frac{\as C_F}{\pi}\frac{2}{1-z}\Theta(1-z-b),~~~
\gamma_{S_U}(z)=\frac{\as C_F}{\pi}\frac{2}{1-z}\Theta(1-z-b).
\end{align}
They satisfy $\gamma_{H_2}+\gamma_{\mJ_q}^{\JD}+\gamma_{S_E}=0$ and $\gamma_{S_H}+\gamma_{S_U}=0$ separately. Hence the
combination $H_2\,\mc{J}_q^{\rm JD}S_E$ is scale invariant by itself and resums the logarithms of $b$ in the part with
$\delta(1-z)$, while the convolution in $z$, $S_H\otimes S_U$, is scale invariant by itself and resums the logarithms of $(1-z)/b$.

\subsubsection{Characteristic scales of the hard-soft and the ultrasoft functions}

In order to resum the logarithms in $S_H$ and $S_U$ we take the Mellin transform,
$\tilde f(N)=\int_0^1dz\,z^{N-1}f(z)$, in the large $N$ limit. For a function $f(z)$ singular at $z=1$ with the
constraint $\Theta(1-z-b)$, we have
\be
\label{h:Mellincut}
\int_0^1dz\,z^{N-1}f(z)\Theta(1-z-b)=\int_0^1dz\,z^{N-1}\bigl[f(z)\bigr]_++\int_0^{1-b}dz\,f(z)+\mc{O}(Nb),
\ee
where the correction is suppressed since $b\ll1-z\sim1/N$. Applying Eq.~\eqref{h:Mellincut} to
Eqs.~\eqref{h:SH} and \eqref{h:SU}, we obtain
\be
\label{h:SHUell}
\tilde S_H\{\ell\}=1+\frac{\as C_F}{\pi}\Bigl(\ell^2+\ell\ln\frac{\mu^2Q^2}{M_{\rm JD}^4}+\frac{\pi^2}{6}\Bigr),~~~
\tilde S_U\{\ell\}=1-\frac{\as C_F}{\pi}\Bigl(\frac12\ell^2+\ell\ln\frac{\mu^2Q^2}{M_{\rm JD}^4}+\frac{\pi^2}{12}\Bigr),
\ee
where $\ell\equiv\ln(b\bar{N})$. Interestingly, the moments depend on $N$ and $b$ only through $b\bar{N}$, and on $\mu$ only through
$\mu Q/M_{\rm JD}^2$. Since $\ell^2+\ell\ln(\mu^2Q^2/M_{\rm JD}^4)=\ell\ln[\mu^2\bar{N}/(Q^2b)]$ and
$\frac12\ell^2+\ell\ln(\mu^2Q^2/M_{\rm JD}^4)=\ell\ln[\mu^2\sqrt{\bar{N}/b}/M_{\rm JD}^2]$, the characteristic scales that minimize the
logarithms are
\be
\label{h:scales}
\mu_{hs}\sim Q\sqrt{\frac{b}{\bar{N}}}\sim Q\sqrt{(1-z)b},~~~
\mu_{us}\sim M_{\rm JD}\Bigl(\frac{b}{\bar{N}}\Bigr)^{1/4}\sim M_{\rm JD}\bigl[(1-z)b\bigr]^{1/4},
\ee
which are different from the naive scales in Eq.~\eqref{h:softmodes}.

This modification comes from the endpoint constraint $\Theta(1-z-b)$, and it is easily understood from the cumulant.
For example, from Eq.~\eqref{h:SH} we have
\be
\label{h:cumH}
\int_z^1dz'\,S_H(z',Q,\mu)=1-\frac{\as C_F}{\pi}\int_b^{1-z}\frac{dx}{x}\ln\frac{\mu^2}{Q^2x^2}
=1-\frac{\as C_F}{\pi}\ln\frac{1-z}{b}\,\ln\frac{\mu^2}{Q^2(1-z)b}.
\ee
At a fixed energy fraction $x$ the logarithm in the integrand would be minimized by the naive scale $Qx$. However, the
observable at a given $z$ receives the contributions of the emissions over the whole range $b<x<1-z$ with the
flat measure $dx/x$. For an ordinary soft function the lower limit is $x\to0$, which is regulated by the
virtual contribution, and the only scale left is the upper limit $x=1-z$. Here the
emission with $x<b$ is inside the JADE jet and does not change $z$, so that the lower limit is the physical
cutoff $x=b$ and the endpoint value enters as the second scale. As a result the integral gives the size of the
range, $\ln[(1-z)/b]$, multiplied by the logarithm of $\mu^2$ over the logarithmic average of the naive scale,
$\langle\ln Q^2x^2\rangle=\ln[Q^2(1-z)b]$. The same holds for $S_U$ with
$\langle\ln M_{\rm JD}^2x\rangle=\ln[M_{\rm JD}^2\sqrt{(1-z)b}]$. Therefore the scales in Eq.~\eqref{h:scales} are the geometric
means of the naive scales at $x=1-z$ and at the endpoint $x=b$,
\be
\mu_{hs}=\sqrt{Q(1-z)\cdot Qb},~~~
\mu_{us}=\sqrt{M_{\rm JD}\sqrt{1-z}\cdot M_{\rm JD}\sqrt b},
\ee
where the naive scales at the endpoint are both equal to the end-soft scale, $Qb=M_{\rm JD}\sqrt b=M_{\rm JD}^2/Q$.
The scales in Eq.~\eqref{h:scales} also satisfy $\mu_{hs}\gg\mu_{us}\gg\mu_{es}$ for $1-z\gg b$, and they merge
continuously into $M_{\rm JD}^2/Q$ as $1-z\to b$. If we employed the naive scales, the unresummed logarithm
$\ln^2[(1-z)/b]$ would remain in the fixed-order functions.

\subsubsection{Resummation}

From Eq.~\eqref{h:SHUell}, or from the moments of Eq.~\eqref{h:gz}, the anomalous dimensions in the moment space are
\be
\label{h:gN}
\tilde\gamma_{S_H}(N)=2\Gamma_C^q(\as)\ln(b\bar{N}),~~~
\tilde\gamma_{S_U}(N)=-2\Gamma_C^q(\as)\ln(b\bar{N}),
\ee
which are proportional to the single logarithm $\ln(b\bar{N})$ reflecting the size of the range, $\ln[(1-z)/b]$.
Here we replaced the one-loop coefficient $\as C_F/\pi$ with the cusp anomalous dimension $\Gamma_C^q$, assuming
that the anomalous dimensions keep the form of Eq.~\eqref{h:gz} beyond one loop. As discussed in Sec.~\ref{sec:intro},
with the reclustering procedure defined there each soft emission is tested against the collinear core independently at
this accuracy, and the nonglobal logarithms from the hemisphere jet boundary, which start at order $\as^2$, are not
included. Solving the RG equations we have
\be
\label{h:sol}
\tilde S_H(N,\mu_F)\,\tilde S_U(N,\mu_F)=(b\bar{N})^{-\eta}\,\tilde S_H(N,\mu_{hs})\,\tilde S_U(N,\mu_{us}),~~~
\eta=2a_\Gamma(\mu_{hs},\mu_{us})\ge0 ,
\ee
where the dependence on the factorization scale $\mu_F$ cancels. To NLL accuracy $\eta$ is given by
\be
\label{h:etaNLL}
\eta=\frac{4C_F}{\beta_0}\Bigl[\ln\frac{\as(\mu_{us})}{\as(\mu_{hs})}
+\Bigl(\frac{\Gamma_1}{\Gamma_0}-\frac{\beta_1}{\beta_0}\Bigr)\frac{\as(\mu_{us})-\as(\mu_{hs})}{4\pi}\Bigr],
\ee
where $\Gamma_0$ and $\Gamma_1$ are given in Eq.~\eqref{cusp}, and $\beta_1=34C_A^2/3-10C_An_f/3-2C_Fn_f$.

The inverse Mellin transform in the large $N$ limit gives
\be
\label{h:invM}
\mc{M}^{-1}\bigl[(b\bar{N})^{-\eta}\bigr]=\frac{e^{-\gamma_E\eta}}{\Gamma(\eta)}\frac{w^{\eta}}{1-z},~~~
w\equiv\frac{1-z}{b}\ge1,
\ee
and each power of $\ell$ in Eq.~\eqref{h:SHUell} is replaced with $-\partial_\eta$. Then the resummed result is
\begin{align}
\bigl[S_H\otimes S_U\bigr](z)&=\tilde S_H\bigl\{-\partial_\eta\bigr\}\,\tilde S_U\bigl\{-\partial_\eta\bigr\}\,
\frac{e^{-\gamma_E\eta}}{\Gamma(\eta)}\frac{w^{\eta}}{1-z} \nnb\\
&=\frac{e^{-\gamma_E\eta}}{\Gamma(\eta)}\frac{w^{\eta}}{1-z}\Biggl[1
+\frac{\as(\mu_{hs})C_F}{\pi}\Bigl(G(w,\eta)-F(w,\eta)\ln\frac{\mu_{hs}^2Q^2}{M_{\rm JD}^4}+\frac{\pi^2}{6}\Bigr) \nnb\\
\label{h:resum}
&\hspace{2.6cm}-\frac{\as(\mu_{us})C_F}{\pi}\Bigl(\frac12G(w,\eta)-F(w,\eta)\ln\frac{\mu_{us}^2Q^2}{M_{\rm JD}^4}+\frac{\pi^2}{12}\Bigr)\Biggr],
\end{align}
where
\be
\label{h:FG}
F(w,\eta)=\ln w-\gamma_E-\psi(\eta),~~~
G(w,\eta)=F(w,\eta)^2-\psi^{(1)}(\eta),
\ee
with $\psi(x)=\Gamma'(x)/\Gamma(x)$ and $\psi^{(1)}(x)=\psi'(x)$. With the scales in Eq.~\eqref{h:scales},
\be
\label{h:canon}
\mu_{hs}^2=Q^2(1-z)b=\frac{M_{\rm JD}^4}{Q^2}\,w,~~~ \mu_{us}^2=M_{\rm JD}^2\sqrt{(1-z)b}=\frac{M_{\rm JD}^4}{Q^2}\sqrt{w},
\ee
Eq.~\eqref{h:resum} simplifies to
\be
\label{h:resumcanon}
\bigl[S_H\otimes S_U\bigr](z)=\frac{e^{-\gamma_E\eta}}{\Gamma(\eta)}\frac{w^{\eta}}{1-z}\Biggl\{1
+\frac{C_F}{\pi}\Bigl(\as(\mu_{hs})-\frac{\as(\mu_{us})}{2}\Bigr)
\Bigl[-F\bigl(\gamma_E+\psi(\eta)\bigr)-\psi^{(1)}(\eta)+\frac{\pi^2}{6}\Bigr]\Biggr\}.
\ee
Therefore, apart from the overall factor $1/(1-z)$, the resummed result depends on $z$ and $b$ only through $w=(1-z)/b$.

An important feature is that the point $z=1-b$ remains the endpoint of the $z$ distribution even after the resummation.
As $1-z\to b$, i.e., $w\to1$, the scales in Eq.~\eqref{h:canon} merge, $\mu_{hs},\mu_{us}\to M_{\rm JD}^2/Q$, and $\eta\to0$.
Using
\be
\frac{e^{-\gamma_E\eta}}{\Gamma(\eta)}w^{\eta}\Bigl\{1,~F(w,\eta),~G(w,\eta)\Bigr\}
~\xrightarrow{\eta\to0}~\Bigl\{\eta,~1,~2\ln w\Bigr\}+\mc{O}(\eta),
\ee
we find that Eq.~\eqref{h:resum} becomes
\be
\label{h:endpoint}
\bigl[S_H\otimes S_U\bigr](z)~\to~\frac{\as C_F}{\pi}\frac{1}{1-z}\ln\frac{1-z}{b}~\to~0 .
\ee
Hence the resummed distribution vanishes continuously at $z=1-b$ as the fixed-order result in Eq.~\eqref{h:Phi1} does.
This holds irrespective of the accuracy of $\Gamma_C^q$ since $\eta$ vanishes when $\mu_{hs}=\mu_{us}$.

Finally, including the evolution of $H_2$, $\mc{J}_q^{\rm JD}$, and $S_E$ from their characteristic scales
$\mu_h\sim Q$, $\mu_c\sim M_{\rm JD}$, and $\mu_{es}\sim M_{\rm JD}^2/Q$, we obtain the resummed hemisphere JADE jet cross section in the region $b\ll1-z\ll1$ as
\begin{align}
\frac{1}{\sigma_0}\frac{d\sigma_{\JD}^{\hm}}{dz}&=\exp\bigl[\mM_E(\mu_h,\mu_c,\mu_{es})\bigr]\,H_2(Q,\mu_h)\,\mc{J}_q^{\rm JD}(M_{\rm JD},\mu_c) \nnb\\
\label{h:final}
&~~~\times S_E\Bigl(\frac{M_{\rm JD}^2}{Q},\mu_{es}\Bigr)\bigl[S_H\otimes S_U\bigr](z),\\
\mM_E(\mu_h,\mu_c,\mu_{es})&=2S_\Gamma(\mu_h,\mu_{es})-4S_\Gamma(\mu_c,\mu_{es})+\ln\frac{\mu_h^2}{Q^2}\,a_\Gamma(\mu_h,\mu_{es}) \nnb\\
\label{h:ME}
&~~~-2\ln\frac{\mu_c^2}{M_{\rm JD}^2}\,a_\Gamma(\mu_c,\mu_{es})-\frac{3C_F}{\beta_0}\ln\frac{\as(\mu_h)}{\as(\mu_c)} ,
\end{align}
where $S_\Gamma$ and $a_\Gamma$ are defined below Eq.~\eqref{njxs}. Here the first three functions with $\mM_E$ resum the
logarithms of $b$, and $[S_H\otimes S_U]$ resums the logarithms of $(1-z)/b$.

\subsection{Numerical analysis}
\label{sec:hemi3}

\begin{figure}[t]
\begin{center}
\includegraphics[width=16.5cm]{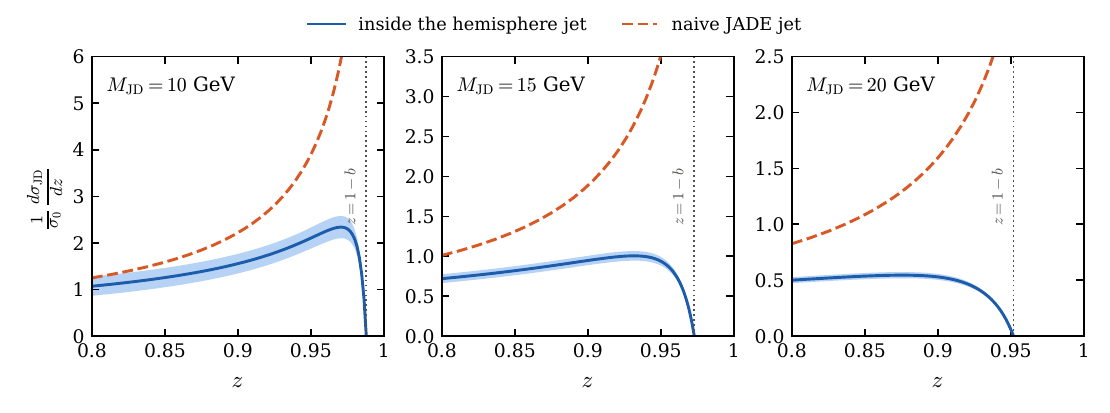}
\end{center}
\vspace{-0.6cm}
\caption{\label{fig:jetX} \baselineskip 3.5ex
JADE jet cross sections at $Q=m_Z$ with $M_{\rm JD}=10,~15,$ and $20~{\rm GeV}$. The solid lines are the resummed
hemisphere JADE jet cross sections, Eq.~\eqref{h:final}, and the bands are the uncertainties from the scale variations
described in the text. The dashed lines are the naive JADE jet cross sections in Eq.~\eqref{njxs}. The vertical
dotted lines denote the endpoint $z=1-b$ of the distribution inside the hemisphere jet.}
\end{figure}

We now present the numerical results of the resummed hemisphere JADE jet cross section, Eq.~\eqref{h:final}, and
compare them with the naive JADE jet cross section in Eq.~\eqref{njxs}. We take $Q=m_Z$ and
$M_{\rm JD}=10,~15,$ and $20~{\rm GeV}$, which correspond to $b=0.012,~0.027,$ and $0.048$, respectively, and employ
the two-loop running of $\as$ with $\as(m_Z)=0.118$. In Fig.~\ref{fig:jetX} both cross sections are denoted as
$(1/\sigma_0)\,d\sigma_{\rm JD}/dz$. The one-loop corrections of the factorized functions are kept to $\mc{O}(\as)$ in both cases.

For the central values of Eq.~\eqref{h:final} we set $\mu_h=Q$, $\mu_c=M_{\rm JD}$, $\mu_{es}=M_{\rm JD}^2/Q$, and
$\mu_{hs}$ and $\mu_{us}$ as in Eq.~\eqref{h:canon}. In order to estimate the perturbative uncertainty we vary
the five scales. For $\mu_h$, $\mu_c$, and $\mu_{es}$ we take the conventional variation
$\mu_i\to2^{e_i}\mu_i$ with $-1\le e_i\le1$. However, the same variation cannot be applied to $\mu_{hs}$
and $\mu_{us}$. From Eq.~\eqref{h:canon} the two scales are separated only by $\mu_{hs}/\mu_{us}=w^{1/4}$,
so that the independent variations by a factor of two would invert the hierarchy unless $w>2^8$, and they would
give $\eta\neq0$ at $w=1$, spoiling the endpoint behavior in Eq.~\eqref{h:endpoint}. Therefore we vary them as
\be
\label{h:profile}
\mu_{hs}=2^{\,e_{hs}\,g(w)}\,Q\sqrt{(1-z)b},~~~
\mu_{us}=2^{\,e_{us}\,g(w)}\,M_{\rm JD}\bigl[(1-z)b\bigr]^{1/4},~~~
g(w)=\tanh\Bigl(\frac{\ln w}{8\ln2}\Bigr),
\ee
with $-1\le e_{hs},e_{us}\le1$. The profile function $g(w)$ approaches one for $w\to\infty$, where
Eq.~\eqref{h:profile} reduces to the conventional variation. As $w\to1$ it vanishes, hence the hard-soft, the
ultrasoft, and the end-soft modes merge into the single soft mode with the scale $M_{\rm JD}^2/Q$ irrespective of the
variation, and the distribution vanishes at $z=1-b$. Moreover, since $g(w)<\ln w/(8\ln2)$ for $w>1$, we always
have $\mu_{hs}>\mu_{us}$ and $\eta>0$. Each scale is varied separately with the others fixed, and the maximal
deviations from the central value are added in quadrature.

The results are shown in Fig.~\ref{fig:jetX}. For the naive JADE jet cross section we set
$\mu_h=Q$, $\mu_{j_Q}=Q\sqrt{1-z}$, $\mu_c=M_{\rm JD}$, and $\mu_s=M_{\rm JD}\sqrt{1-z}$ in Eq.~\eqref{njxs}.
The uncertainty of the hemisphere JADE jet cross section is $10$--$19\,\%$ for $M_{\rm JD}=10~{\rm GeV}$,
$5$--$8\,\%$ for $M_{\rm JD}=15~{\rm GeV}$, and about $5\,\%$ for $M_{\rm JD}=20~{\rm GeV}$ in the region $0.8\le z<1-b$.
It mainly comes from the variations of the soft scales $\mu_{us}$, $\mu_{hs}$, and $\mu_{es}$, and it grows as $M_{\rm JD}$ decreases since the
soft scales become low. For example, we have $\mu_{us}\approx 2~{\rm GeV}$ at $z=0.8$ for $M_{\rm JD}=10~{\rm GeV}$.
We also note that $w$ is not very large for the given parameters, $w\approx17,~7,$ and $4$ at $z=0.8$,
respectively, so that the logarithm $\ln w$ is moderate here. The region $b\ll1-z\ll1$ becomes wider for larger $Q/M_{\rm JD}$.

Figure~\ref{fig:jetX} shows that the two cross sections behave in a completely different way as $z$ increases.
The naive cross section increases monotonically toward $z=1$, while the hemisphere JADE jet cross section
turns over at $w\approx2.5$ and vanishes at $z=1-b$. The difference comes from the phase space of the soft gluon that is
not merged into the JADE jet. Let the gluon have the energy fraction $x=1-z$ and the angle $\theta$
from the jet axis, $\tan^2(\theta/2)=k_-/k_+$. From the merging condition $\kp<xM_{\rm JD}^2$, in both cases the gluon is
merged into the JADE jet when
\be
\label{h:catch}
\tan^2\frac{\theta}{2}<\frac{b}{x}.
\ee
Therefore the JADE jet has no fixed angular size. The softer the gluon is, the wider the region from which it is merged.
Only the radiation emitted outside this region reduces $z$, and the two cross sections differ in how far this outside
region extends.

For the naive JADE jet the gluon can be emitted in any direction outside the region in Eq.~\eqref{h:catch},
including the hemisphere opposite to the JADE jet. The region in Eq.~\eqref{h:catch} becomes wider as $x$ decreases and
extends into the opposite hemisphere for $x<b$, but there always remains the region outside it,
$b/x<\tan^2(\theta/2)\lesssim1/x$, where the gluon is not merged and reduces $z$. As a result the phase space of the unmerged radiation,
$xM_{\rm JD}^2<\kp\lesssim xQ^2$, has the logarithmic size $\ln(1/b)$ independent of $x$, and at NLO we have
\be
\label{h:naive1}
\frac{1}{\sigma_0}\frac{d\sigma_{\rm JD}}{dz}\bigg|_{z<1}=\frac{\as C_F}{2\pi}\,\frac{1}{1-z}\Bigl(2\ln\frac1b-\frac32\Bigr).
\ee
Since this phase space never closes, the distribution is singular at $z=1$. After the resummation it becomes
$(1-z)^{-1+\eta}$ in Eq.~\eqref{njxs}, where $\eta\approx(\as C_F/\pi)\ln(1/b)$ is positive and smaller than one in the
perturbative region. Hence the Sudakov suppression makes the cumulative distribution vanish as $(1-z)^{\eta}$ and smears
the contribution with $\delta(1-z)$ over $z<1$, but the distribution itself keeps increasing until
$\mu_s=M_{\rm JD}\sqrt{1-z}$ reaches the nonperturbative region.

For the hemisphere JADE jet, only the constituents of the hemisphere jet are reclustered and $z$ is normalized to
the hemisphere jet. Hence the radiation in the opposite hemisphere plays no role: it is neither merged nor counted as the
unmerged radiation, and does not affect $z$. The gluon should be in the same hemisphere,
$\tan^2(\theta/2)<1$, and the phase space of the unmerged radiation is strongly restricted by the hemisphere jet
boundary to $xM_{\rm JD}^2<\kp<x^2Q^2$. Its logarithmic size is $\ln(x/b)$, which gives the NLO result in Eq.~\eqref{h:Phi1},
\be
\frac{1}{\sigma_0}\frac{d\sigma_{\JD}^{\hm}}{dz}\bigg|_{z<1}=\frac{\as C_F}{2\pi}\,\frac{2}{1-z}\ln\frac{1-z}{b}\,\Theta(1-z-b).
\ee

In contrast to the naive case, this phase space shrinks as $x=1-z$ decreases and closes at $x=b$, where the region in
Eq.~\eqref{h:catch} covers the whole hemisphere. A gluon with $x<b$ in the hemisphere is always merged into the JADE jet
and cannot change $z$. Therefore the region $0<1-z<b$ is kinematically forbidden, and the corresponding radiation
contributes only to the part with $\delta(1-z)$, which is not shown in Fig.~\ref{fig:jetX}. This is the reason why the
hemisphere JADE jet cross section turns over and vanishes at $z=1-b$. The same feature persists after the
resummation: in contrast to the naive case, $\eta=2a_\Gamma(\mu_{hs},\mu_{us})$ depends on $z$ through $\ln w$ and vanishes
at the endpoint, and the uncertainty band in Fig.~\ref{fig:jetX} also closes there since the three soft scales merge.

This comparison shows the advantage of defining the JADE jet inside the hemisphere jet. The naive JADE jet cross
section is dominated by the wide-angle soft radiation in the opposite hemisphere for $1-z<\sqrt b$, and it becomes
sensitive to the nonperturbative region as $z\to1$. On the other hand, the hemisphere jet boundary removes this
radiation, which is the main source of the problem of the JADE algorithm discussed in Sec.~\ref{sec:intro}, and the distribution ends
at the perturbative endpoint $z=1-b$, where all the soft scales are bounded from below by $M_{\rm JD}^2/Q$. Therefore the
hemisphere JADE jet cross section in the large $z$ region is calculable in perturbation theory up to the endpoint as
long as $M_{\rm JD}^2/Q\gg\Lambda_{\rm QCD}$, and the large logarithms of $b$ and $(1-z)/b$ are systematically resummed through
the factorization. We expect the same features for the JADE jet inside the
$\rm{k_T}$-type jet in Sec.~\ref{sec:JFF}, where $Q$ is replaced with $E_JR$.

It is also instructive to compare the JADE jet with the soft drop grooming~\cite{Larkoski:2014wba},
which also reclusters the constituents of a jet in the C/A order. Soft drop removes the soft wide-angle radiation by a
criterion on the energy fraction and the angle, and the energy fraction of the groomed jet is infrared and collinear safe
only for the angular exponent $\beta>0$. On the other hand, the JADE criterion is
given by a single invariant mass $M_{\rm JD}$. The mass of the JADE jet is bounded by construction, and its energy
fraction is infrared and collinear safe with a finite probability at $z=1$ and an endpoint at $z=1-b$. Since the JADE jet
keeps the radiation with $x<b$ at any angle inside the mother jet, it does not remove the soft contamination as soft drop
does, and the two procedures are complementary to each other.

\section{Conclusion}
\label{sec:conc}

We have studied the fragmentation of an energetic parton to a jet clustered with the JADE algorithm, which is characterized by the small maximal invariant mass $M_{\rm JD}$ rather than by a jet radius. The FFJs for the JADE jet have been computed at NLO. They satisfy the DGLAP evolution and the momentum sum rule, so that the JADE jet cross section is scale invariant and IR finite in the same way as that for the $\rm{k_T}$-type jet. In the large $z$ region, the FFJ is refactorized into the integrated jet function and the soft function with the characteristic scales $M_{\rm JD}$ and $M_{\rm JD}\sqrt{1-z}$, respectively. We have applied this result to the naive JADE jet production in $e^+e^-$ annihilation near threshold and resummed the large logarithms to NLL accuracy.

Since the JADE algorithm alone merges soft particles separated by a large angle, we have considered the JADE jet defined inside a $\rm{k_T}$-type jet or a hemisphere jet. The constituents of the mother jet are reclustered in the C/A order, and each recombination is tested with the invariant mass criterion of the JADE algorithm. With this procedure, at the accuracy considered in this paper, the phase space constraint for multiple emissions is given by the product of the constraints for the individual emissions. The resulting JADE JFF inside the $\rm{k_T}$-type jet is IR finite and scale invariant, hence it is calculable in perturbation theory, and it depends on $R$ and $M_{\rm JD}$ only through $b=M_{\rm JD}^2/(\EJR)$. In the region $1-z\sim b\ll 1$, it is factorized into the hard-collinear, collinear, and csoft functions with the scales $E_JR$, $M_{\rm JD}$, and $M_{\rm JD}^2/(E_JR)$, respectively, and we have confirmed the factorization at one loop.

For the hemisphere jet in $e^+e^-$ annihilation, the same structure holds in the region $1-z\sim b$ with $b=M_{\rm JD}^2/Q^2$. In the region $b\ll 1-z\ll 1$, the soft function contains the additional large logarithm of $(1-z)/b$, and we have refactorized it into the hard-soft, ultrasoft, and end-soft functions. Since the soft radiation with the energy fraction smaller than $b$ is always merged into the JADE jet, the distribution has the endpoint at $z=1-b$. This endpoint constraint modifies the characteristic scales of the hard-soft and the ultrasoft functions into the geometric means of their naive scales and the end-soft scale $M_{\rm JD}^2/Q$. Based on this, we have resummed the large logarithms of $b$ and $(1-z)/b$ to NLL accuracy. The resummed distribution vanishes continuously at $z=1-b$ as the fixed-order result does.

The numerical analysis shows that the hemisphere JADE jet cross section behaves in a completely different way from the naive JADE jet cross section, which keeps increasing toward $z=1$. The difference comes from the hemisphere jet boundary. It removes the wide-angle soft radiation in the opposite hemisphere and strongly restricts the phase space of the soft radiation that is not merged into the JADE jet. As a result, the hemisphere JADE jet cross section in the large $z$ region is calculable in perturbation theory up to the endpoint as long as $M_{\rm JD}^2/Q\gg\Lambda_{\rm QCD}$.

Several issues remain for future work. The nonglobal logarithms from the boundary of the mother jet, which start at order $\as^2$, and the clustering effects beyond the accuracy considered here are not included in our results, and they need to be examined for higher precision. The refactorization of the soft function can also be applied to the csoft function for the $\rm{k_T}$-type jet with $Q$ replaced by $E_JR$. Combined with Eq.~\eqref{facsubJADE}, it will enable us to study the JADE jet in hadron collisions. It is also necessary to match the resummed result onto the fixed-order result away from the large $z$ region and to include the gluon-initiated jet. Since the JADE jet is defined by a single invariant mass and its energy fraction is perturbatively calculable, we expect that it will be useful for identifying the hadronic decay products of a boosted heavy particle and for studying other substructure observables inside the jet.

\acknowledgments

This study was supported by the Research Program funded by Seoul National University of Science and Technology. During the preparation of this work, the author used the large language model Claude (Anthropic) to typeset the author's handwritten notes in \LaTeX, to assist in drafting and improving the text of the manuscript, to cross-check the equations and the numerical implementation against the author's own results, and to survey the related literature. All the calculations and results in this paper were derived by the author. All AI-generated content was reviewed and verified by the author, who takes full responsibility for the content of this publication.


\bibliographystyle{apsrev4-2}
\bibliography{fullrefs,jade4refs}


\end{document}